\documentclass[iicol,sn-mathphys-num]{sn-jnl}

\usepackage{amsmath,amssymb}
\usepackage{graphicx,xcolor}
\usepackage{tikz}
\usepackage{axodraw2}
\usepackage{booktabs}
\usepackage{etoolbox}
\usepackage{multicol}
\AtBeginEnvironment{thebibliography}{\interlinepenalty=10000}
\usepackage{cuted}
\hypersetup{colorlinks=true,citecolor=blue,linkcolor=blue,urlcolor=blue}
\allowdisplaybreaks

\newcommand{\G}[2]{G(#1;#2)}            % Goncharov polylogarithm
\newcommand{\Mc}{\mathcal{M}}           % master integrals, normalization used in the calculation
\newcommand{\Mch}{\hat{\mathcal{M}}}
\newcommand{\Geps}{\Gamma_{\epsilon}}

\begin{document}

\AddToHookNext{shipout/foreground}{%
  \put(\dimexpr1in+\hoffset+\oddsidemargin+\textwidth\relax,-1in){%
    \makebox(0,35)[r]{\normalfont\normalcolor\small {UWThPh 2026-15}}\makebox(0,10)[r]{\normalfont\normalcolor\small {SI-HEP-2026-40}}\makebox(0,-15)[r]{\normalfont\normalcolor\small {P3H-26-119}}}}
\appto\addressfont{\setlength{\parskip}{4pt}}
\title[One-loop soft-gluon current with massive quarks]{On the one-loop soft-gluon current with massive quarks}

\author[1]{\fnm{Guido} \sur{Bell}}\email{bell@physik.uni-siegen.de}
\author[2]{\fnm{Alessandro} \sur{Broggio}}\email{alessandro.broggio@univie.ac.at}
\author[1]{\fnm{Sebastian} \sur{Edelmann}}\email{Sebastian.Edelmann@physik.uni-siegen.de}
\author[3,4]{\fnm{Andrea} \sur{Ferroglia}}\email{aferroglia@citytech.cuny.edu}
\author[2]{\fnm{Rudi} \sur{Rahn}}\email{rudi.rahn@univie.ac.at}

\affil[1]{\orgdiv{Theoretische Physik 1, Center for Particle Physics Siegen and Cluster of Excellence ``Color meets Flavor''},
  \orgname{Universit\"at Siegen},
  \orgaddress{\street{Walter-Flex-Strasse 3}, \postcode{57068} \city{Siegen}, \country{Germany}}}
\affil[2]{\orgdiv{Faculty of Physics}, \orgname{University of Vienna},
  \orgaddress{\street{Boltzmanngasse 5}, \postcode{A-1090} \city{Wien}, \country{Austria}}}
\affil[3]{\orgdiv{Physics Department},
  \orgname{New York City College of Technology, The City University of New York},
  \orgaddress{\street{300 Jay Street}, \city{Brooklyn}, \state{NY} \postcode{11201}, \country{USA}}}
\affil[4]{\orgname{The Graduate School and University Center, The City University of New York},
  \orgaddress{\street{365 Fifth Avenue}, \city{New York}, \state{NY} \postcode{10016}, \country{USA}}}

\abstract{\unboldmath
The soft-gluon current describes the emission of a soft gluon from a hard-scattering process. Beyond next-to-leading order, its loop corrections enter infrared subtraction schemes and the calculation of soft functions, and hence the resummation of large logarithms. At one loop, the current is known exactly in the dimensional regulator $\epsilon$, except for the case of two massive emitters. There, one master integral was determined in the time-like region only as a one-dimensional integral representation, and the current was expanded through $\mathcal{O}(\epsilon)$. Higher orders in $\epsilon$ enter the finite parts of soft functions, because the phase-space integration over the gluon momentum generates poles in $\epsilon$. With the method of differential equations, we compute this master integral in two forms. Solved at fixed $\epsilon$, the equations give it in terms of Appell and Gauss hypergeometric functions. Solved order by order, the same equations determine the coefficients of every order in $\epsilon$ as linear combinations of Goncharov polylogarithms of a single argument, over an alphabet of three letters. The results are checked numerically against \texttt{AMFlow}, both at finite values of $\epsilon$ and in an expansion in $\epsilon$. Our results determine the one-loop soft current for two massive emitters in closed form.
}


\maketitle

%%%%%%%%%%%%%%%%%%%%%%%%%%%%%%%%%%%%%%%%
\section{Introduction}
\label{sec:introduction}
%%%%%%%%%%%%%%%%%%%%%%%%%%%%%%%%%%%%%%%%

The factorization of QCD scattering amplitudes in the soft and collinear
limits is central to precision studies at particle colliders. It underlies
local and non-local infrared (IR) subtraction schemes,
the resummation of large logarithms, and the modeling of realistic final
states in Monte-Carlo event generators.

In this work we are concerned with the soft limit. When a gluon of momentum $q$
becomes soft, an amplitude with $n$ hard partons and the gluon factorizes into
the amplitude without the gluon, multiplied by a universal soft-gluon current
$J_a^\mu(q)$,
\begin{equation}
  \bigl|\mathcal{M}_a(n+1;q)\bigr\rangle \;\xrightarrow{\;q\to 0\;}\;
  J_a^{\mu}(q)\,\varepsilon^{*}_\mu(q)\,\bigl|\mathcal{M}(n)\bigr\rangle\,,
  \label{eq:softlimit}
\end{equation}
where $a$ is the color index and $\varepsilon^{*}_\mu(q)$ the polarization vector of the soft gluon. The perturbative expansion of the current is
\begin{equation}
  J_a^{\mu}=J_a^{(0)\mu}+J_a^{(1)\mu}+\dots\,,
  \label{eq:currentexp}
\end{equation}
where the superscript in parentheses counts the powers of $\alpha_s$ relative to
the tree-level current $J_a^{(0)\mu}$. At tree level the current is given by eikonal emission off
the hard partons with momenta $p_i$,
\begin{equation}
  J_a^{(0)\mu}(q)=g_s\mu^{\epsilon}\sum_{i=1}^{n}\mathbf{T}_i^a\,e_i^\mu\,,
  \qquad e_i^\mu=\frac{p_i^\mu}{p_i\cdot q}\,,
  \label{eq:tree}
\end{equation}
where $\mathbf{T}_i^a$ is the color-charge operator of parton $i$, and
$p_i^2=m_i^2$ can be zero or not. We work in $d=4-2\epsilon$ dimensions, and
$\mu$ is the scale of dimensional regularization. The current is unrenormalized,
and $g_s$ denotes the bare coupling. Renormalizing the coupling only adds a
multiple of $J_a^{(0)\mu}$ to $J_a^{(1)\mu}$. At one loop, the current takes
the form
\begin{equation}
\begin{split}
  J_a^{(1)\mu}(q)&=g_s\mu^{\epsilon}\, i f^{abc}\sum_{i\neq j}
  \mathbf{T}_i^b\mathbf{T}_j^c\,\bigl(e_i^\mu-e_j^\mu\bigr)\\
  &\quad\times g_{ij}^{(1)}(\epsilon,q,p_i,p_j)\,,
\end{split}
  \label{eq:oneloop}
\end{equation}
where $g^{(1)}_{ij}=\mathcal{O}(\alpha_s)$ is a scalar function of $\epsilon$
and the momenta $q$, $p_i$ and $p_j$. Here $i$ and $j$ are the two partons
that span the loop~\cite{Bierenbaum:2011gg}.  We
split $g^{(1)}_{ij}$ into its real and imaginary parts,
\begin{equation}
  g_{ij}^{(1)}=R_{ij}+i\pi I_{ij}\,,
  \label{eq:RIdef}
\end{equation}
with $R_{ij}$ and $I_{ij}$ real. The color and Lorentz structure of
eq.~\eqref{eq:oneloop} is fixed, so $g^{(1)}_{ij}$ determines the one-loop
current. In the following, we refer to $g^{(1)}_{ij}$ as the current as well.

For massless partons, the soft limit of one-loop amplitudes was first studied
in~\cite{Bern:1995ix}. The one-loop current was then
derived to all orders in $\epsilon$, for color-ordered amplitudes
in~\cite{Bern:1998sc,Bern:1999ry} and for general color
in~\cite{Catani:2000pi}. The two-loop current followed
in~\cite{Duhr:2013msa,Li:2013lsa}. The generalization to massive emitters was
obtained in~\cite{Bierenbaum:2011gg} and simplified
in~\cite{Czakon:2018iev}. The results of~\cite{Bierenbaum:2011gg,Czakon:2018iev} are given as
expansions in $\epsilon$. For loops spanned by one massive and one massless
parton, the underlying integrals are known exactly in $d$ dimensions in terms
of hypergeometric functions. The published expansion stops at
$\mathcal{O}(\epsilon^2)$, which suffices for next-to-next-to-leading order (NNLO) computations.

 For two massive
partons (``Case~3'' of~\cite{Bierenbaum:2011gg}), the most complicated master
integral, the box integral $M_3$, is known in closed form only for space-like
kinematics. In the time-like region relevant for $t\bar t$ production, only a
one-dimensional integral representation, exact in $d$, was available. It was
expanded through
$\mathcal{O}(\epsilon)$~\cite{Bierenbaum:2011gg}. A compact
expression through $\mathcal{O}(\epsilon)$ in terms of classical
polylogarithms was given in~\cite{Czakon:2018iev}.

\begin{figure*}[t]
\begin{center}
\scalebox{0.85}{%
\begin{picture}(370,175)(-25,0)
\SetWidth{1.}
% ---------- amplitude (left) ----------
% incoming massless partons
\ArrowLine(15,140)(75,85)
\ArrowLine(75,85)(15,30)
\Text(10,148)[r]{$q\;(k)$}
\Text(10,22)[r]{$\bar q\;(l)$}
% outgoing top quarks (double lines)
\Line[double,sep=2.5](82,92)(150,150)
\Line[double,sep=2.5](82,78)(150,20)
% one-loop exchange through a three-gluon vertex
\SetColor{Blue}
\Gluon(116,121)(126,85){2}{5}
\Gluon(116,49)(126,85){2}{5}
\Vertex(126,85){1.5}
\SetColor{Black}
\Vertex(116,121){1.5}
\Vertex(116,49){1.5}
\GCirc(75,85){11}{0.85}
% ---------- cut ----------
\SetColor{Red}
\DashLine(160,5)(160,165){4}
\SetColor{Black}
% ---------- conjugate amplitude (right) ----------
\Line[double,sep=2.5](170,150)(238,92)
\Line[double,sep=2.5](170,20)(238,78)
\Text(146,160)[rb]{$t\;(i)$}
\Text(146,10)[rt]{$\bar t\;(j)$}
% line of parton k split at the gluon attachment (275,112.5): one arrow on each side
\ArrowLine(275,112.5)(305,140)
\ArrowLine(245,85)(275,112.5)
\ArrowLine(305,30)(245,85)
\Text(310,148)[l]{$q\;(k)$}
\Text(310,22)[l]{$\bar q\;(l)$}
% soft gluon: from the three-gluon vertex across the cut to parton k
\SetColor{Blue}
\Gluon(126,85)(275,112.5){2}{22}
\Text(200,82)[t]{$g(q)$}
\SetColor{Black}
\Vertex(275,112.5){1.5}
\GCirc(245,85){11}{0.85}
\end{picture}}
\end{center}
\caption{Example of a tripole contribution to the interference~\eqref{eq:M1-square} in
$q\bar q\to t\bar t$ with four colored partons. The top quarks $i$ and $j$ (double
lines) span the loop, so that both emitters are massive; the soft gluon
$q$ is emitted from the three-gluon vertex of the loop and absorbed by the
massless parton $k$ in the complex-conjugate amplitude. The vertical dashed line
is the final-state cut.}
\label{fig:tripole}
\end{figure*}
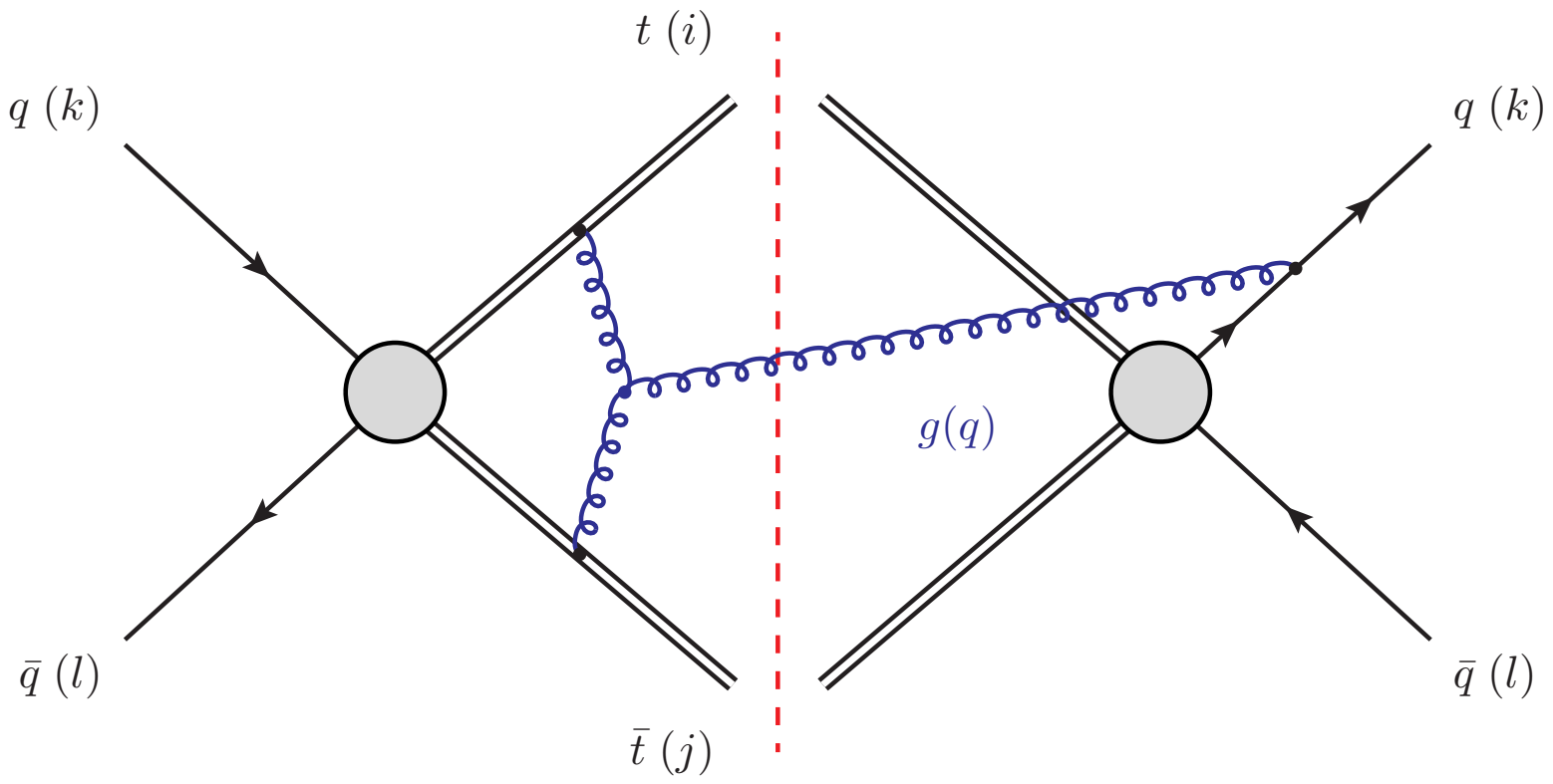

In this paper we obtain the master integral $M_3$ in the time-like region in closed form in $d$
dimensions and its coefficients in the $\epsilon$ expansion at any order. Both results follow from the
differential equations satisfied by the master integrals. The system is triangular, so
at fixed $\epsilon$ each equation is solved by one integration. This gives
$M_3$ in terms of two Appell functions $F_1$ and Gauss hypergeometric functions
${}_2F_1$, whose arguments lie between $0$ and $1$ in the entire physical
region. Solved order by order, the same equations give an explicit formula for
the coefficient of $\epsilon^n$, valid for every $n$.
The formula involves Goncharov polylogarithms of a single argument, with
letters from the alphabet $\{0,1,\kappa\}$, where $\kappa$ is defined in
eq.~\eqref{eq:xk} below. The argument of the polylogarithms depends only on the relative
velocity of the heavy quarks, and the letter $\kappa$ only on the emission angle
of the gluon.
The coefficients of these polylogarithms are fixed by the boundary values at threshold, which are
known exactly in $\epsilon$. The cases with at least one massless emitter were
already known exactly in $d$
dimensions~\cite{Bern:1998sc,Bern:1999ry,Catani:2000pi,Bierenbaum:2011gg}. With
the result for two massive emitters obtained here, the
one-loop current is now known in closed form in $d$ dimensions,
and at any order in $\epsilon$, for every pair of emitters.

The soft-gluon current is directly related to soft functions defined in Soft-Collinear
Effective Theory (SCET), which are given by vacuum matrix elements of
time-ordered and anti-time-ordered products of soft Wilson lines along the directions of the hard partons,
time-like for massive partons and light-like for massless ones. The real
radiation is restricted by an observable-specific measurement function. Soft functions enter the
factorization theorems used for resummation and for non-local subtractions,
e.g.\ for $t\bar t$ production at small transverse
momentum~\cite{Angeles-Martinez:2018mqh,Catani:2023tby,Devoto:2025eyc}, for 0-jettiness~\cite{Bell:2026pou},
for $N$-jettiness~\cite{Agarwal:2026dnj} and for $t\bar t$ production near
the partonic threshold, where the additional radiation is soft~\cite{Wang:2018vgu}.

A single real emission from the Wilson lines
is described by the current of eq.~\eqref{eq:softlimit}. At
$\mathcal{O}(\alpha_s)$ the soft function is given by the square of the
tree-level current $J_a^{(0)\mu}$, integrated over the phase space of the gluon with the
measurement function. Its color structure is a sum over dipoles,
$\mathbf{T}_i\cdot\mathbf{T}_j$. At $\mathcal{O}(\alpha_s^2)$ the
single-emission contribution is the interference of $J^{(1)\mu}_a$ with
$J^{(0)\mu}_a$. At $\mathcal{O}(\alpha_s^3)$ it is the square of
$J^{(1)\mu}_a$ plus the interference of $J^{(2)\mu}_a$ with $J^{(0)\mu}_a$.
Contributions with more than one real emission, at tree level or at one loop,
involve multi-soft
currents~\cite{Catani:1999ss,Czakon:2011ve,Catani:2019nqv,Zhu:2020ftr,Czakon:2022dwk},
and are not considered here.

The one-loop correction to the squared amplitude, i.e.\ the interference of the
tree-level and one-loop currents summed over the polarizations and color of the
gluon, reads~\cite{Bierenbaum:2011gg}
\begin{align}
&\bigl\langle \mathcal{M}_a^{(0)}(n+1;q) \bigr| \mathcal{M}_a^{(1)}(n+1;q)  \bigr\rangle  + \mathrm{c.c.}
  \nonumber\\
&\quad = -4\pi \alpha_s\mu^{2\epsilon} \Bigg\{
  2C_A\sum_{i\neq j} \left(e_{ij}-e_{ii}\right) R_{ij} \nonumber\\
&\qquad\times
  \bigl\langle \mathcal{M}^{(0)}(n) \bigr| \mathbf{T}_i\cdot \mathbf{T}_j \bigl| \mathcal{M}^{(0)}(n)  \bigr\rangle
\label{eq:M1-square}\\
&\quad -  4\pi\sum_{i\neq j\neq k} e_{ik}I_{ij} \nonumber\\
&\qquad\times
  \bigl\langle \mathcal{M}^{(0)}(n)\bigr| f^{abc}\mathbf{T}_i^a\mathbf{T}_j^b\mathbf{T}_k^c
  \bigl| \mathcal{M}^{(0)}(n)  \bigr\rangle + \ldots \Bigg\}, \nonumber
\end{align}
with $e_{ij}=e_i\cdot e_j$. The superscripts $(0)$ and $(1)$ denote the
tree-level and one-loop terms of the amplitudes of eq.~\eqref{eq:softlimit}.
The first term is a dipole term: the emitter coincides with a parton of the
loop, and only the real part $R_{ij}$ of $g^{(1)}_{ij}$ contributes. The second term is a color-tripole
term: the emitter $k$ differs from the partons $i$ and $j$ that span the loop.
Its color operator is $i f^{abc}\mathbf{T}_i^a\mathbf{T}_j^b\mathbf{T}_k^c$,
where the factor $i f^{abc}$ and the generators of partons $i$ and $j$ come from the
one-loop current~\eqref{eq:oneloop}, and $\mathbf{T}_k^c$ from the tree-level
current~\eqref{eq:tree}. Since generators of different partons commute and
$f^{abc}$ is real, this operator is anti-Hermitian. Only the imaginary part $I_{ij}$ of $g^{(1)}_{ij}$ therefore survives the addition of the complex conjugate.
Note that a non-vanishing tripole contribution requires at least four colored hard partons. For three, color
conservation and the antisymmetry of $f^{abc}$ make the color factor vanish.
A four-parton example is $q\bar q\to t\bar t$, with $i$ and $j$ the top quarks
and $k$ a massless parton (see fig.~\ref{fig:tripole}).

\begin{table*}[t]
\centering
\caption{Orders in the dimensional regulator needed in different contributions
to the soft function. Individual terms are the single terms of the sums over
the legs in eq.~\eqref{eq:oneloop-ei}. The pole order
$p$ is that of an individual term after the integration over the phase space of
the soft gluon. The order $a$ refers to the leading pole of the factor that
multiplies $g^{(1)}_{ij}$ and comes from the current on the other side of the
final-state cut. The last two columns give the highest order $n$ of
$g^{(1)}_{ij}$ needed in an individual term and after the sum over the legs has been performed. We focus throughout on the case of two massive emitters $i,j$.} \label{tab:orders}
\begin{tabular}{llcccc}
\toprule
 & & & & \multicolumn{2}{c}{highest $n$ needed}\\
\cmidrule(l){5-6}
order & contribution & $p$ & $a$ & individual terms & sum over legs\\
\midrule
NNLO   & dipole  & 1 & 0 & 1 & 1\\
NNLO   & tripole, massless $k$          & 2 & 0 & 2  & 1 \\
N$^3$LO & dipole & 1 & $\le 2$ & 3 & 3\\
N$^3$LO & tripole, massless $k$ & 2 & $\le 2$ & 4 & 3\\
\bottomrule
\end{tabular}
\end{table*}

In a soft-function calculation, the matrix element in
eq.~\eqref{eq:M1-square} is integrated over the phase space of the soft gluon,
weighted with the measurement function $\mathcal{F}(q)$ that defines the
observable. The color operators are usually kept as operators in color space. The
resulting real--virtual contribution to the bare NNLO soft function takes the
form~\cite{Bell:2023yso,Bell:2026pou}
\begin{equation}
\begin{split}
\mathbf{S}^{\mathrm{RV}} &= C_A\sum_{i<j}\mathbf{T}_i\cdot\mathbf{T}_j\,S^{\mathrm{Re}}_{ij}\\
&\quad+\sum_{i\neq j\neq k}f^{abc}\,\mathbf{T}_i^a\mathbf{T}_j^b\mathbf{T}_k^c\,S^{\mathrm{Im}}_{ijk}\,,
\end{split}
\label{eq:SRV}
\end{equation}
with
\begin{align}
S^{\mathrm{Re}}_{ij}&\propto\int\! d^dq\,\delta^+(q^2)\,\mathcal{F}(q)\,\bigl(2e_{ij}-e_{ii}-e_{jj}\bigr)\,R_{ij}\,,\nonumber \\
S^{\mathrm{Im}}_{ijk}&\propto\int\! d^dq\,\delta^+(q^2)\,\mathcal{F}(q)\,e_{ik}\,I_{ij}\,,
\label{eq:SReIm}
\end{align}
where $\delta^+(q^2)=\delta(q^2)\,\theta(q^0)$. The symbol $\propto$ hides
constant prefactors: the coupling, $\mu^{2\epsilon}$, the numerical factors of
eq.~\eqref{eq:M1-square}, and the normalization of the phase-space integral,
which depends on the definition of the soft function. The dipole term of
eq.~\eqref{eq:M1-square} has been symmetrized in $i\leftrightarrow j$, using
$g^{(1)}_{ij}=g^{(1)}_{ji}$. The dipole coefficients thus involve
only $R_{ij}$, and the tripole coefficients only $I_{ij}$. Both functions
depend on the gluon momentum and have to be integrated over the one-particle
phase space. In the form of eq.~\eqref{eq:SReIm},
the results of~\cite{Czakon:2018iev} through $\mathcal{O}(\epsilon)$ were used
in~\cite{Bell:2026pou} to compute the NNLO 0-jettiness soft function for
$t\bar t$ production.

\paragraph{Which orders in $\epsilon$ are needed}

Although our results cover every order in $\epsilon$, it is useful to understand
which orders enter soft functions in practice, and why orders beyond
$\mathcal{O}(\epsilon)$ are needed. Tab.~\ref{tab:orders} shows 
to which order in $\epsilon$ the expansion of $g^{(1)}_{ij}$ is needed when calculating the finite contribution to the soft function (for two massive partons $i$ and $j$). Due to cancellations between collinear singularities in the sum over the legs, this order can be lower for the sum than for individual terms in the sum.
Both orders follow from counting the highest poles in the respective phase-space integrations.

The counting depends on how the sums over the legs are organized.
Eq.~\eqref{eq:M1-square} follows from a rewriting of
eq.~\eqref{eq:oneloop}. In the term with $e_j^\mu$ we rename
$i\leftrightarrow j$ and $b\leftrightarrow c$. Since generators of different
partons commute, and since $g^{(1)}_{ij}=g^{(1)}_{ji}$ and
$f^{acb}=-f^{abc}$, this term equals minus the one with $e_i^\mu$, so that
\begin{equation}
J_a^{(1)\mu}(q)=2g_s\mu^{\epsilon}\, i f^{abc}\sum_{i\neq j}
\mathbf{T}_i^b\mathbf{T}_j^c\,e_i^\mu\,g_{ij}^{(1)}\,.
\label{eq:oneloop-ei}
\end{equation}
Each term now contains a single eikonal vector $e_i^\mu$, where $i$ is one of
the two partons spanning the loop. Contracting it with the tree-level current for $k\neq i\neq j$ gives the factors $e_{ik}$ of eq.~\eqref{eq:M1-square}. We call the single
terms of the sums over the legs in this representation individual terms.

Performing the integration over the soft-gluon phase space produces poles $\epsilon^{-p}$.
When all eikonal factors involve massive emitters, the poles are of soft origin only, so
$p=1$. When an eikonal factor involves a massless parton $k$, the region
$q\parallel p_k$ can give an additional collinear singularity. In
eq.~\eqref{eq:M1-square}, each tripole term $(i,j,k)$ contains the single
eikonal factor $e_{ik}$, which is singular for $q\parallel p_k$. After the
integration over $q$, each of these terms therefore has a pole of order $p=2$
on its own.

Collinear singularities associated with different massless partons lie in
disjoint angular regions. Every eikonal factor multiplying either the real or the imaginary part of $g^{(1)}_{ij}$
contains a massive index, and $g^{(1)}_{ij}$ itself is regular in all
collinear limits. Hence $p\le2$ for every individual term. Let
$\epsilon^{-a}$ be the leading pole of the other factor that multiplies
$g^{(1)}_{ij}$ in the squared current: $a=0$ for the tree-level current,
$a=2$ for the real part of another one-loop function, and $a=1$ for its
imaginary part. A term $\epsilon^n$ of $g^{(1)}_{ij}$ then reaches the finite
part of an individual term if $n\le p+a$. This gives the column ``individual
terms'' of tab.~\ref{tab:orders}.

In the sum over the legs the collinear singularities
cancel~\cite{Bell:2026pou}.
This cancellation is most easily seen from eq.~\eqref{eq:oneloop}, where each
term of the sum contains the difference $e_i^\mu - e_j^\mu$.
For a massless parton $k$ and $q\parallel p_k$ one
has $e_i\cdot p_k=e_j\cdot p_k$. Hence $(e_i-e_j)\cdot e_k$ is less singular
than $e_{ik}$ in this limit, and its angular integral gives no collinear pole.
The sum over legs therefore has $p=1$, like the dipole terms in rows 1 and 3 of
tab.~\ref{tab:orders}, and the condition $n\le p+a$ gives the last column.

The first row explains why the massive--massive case was truncated at
$\mathcal{O}(\epsilon)$ in~\cite{Bierenbaum:2011gg}. The second row shows that
the $\mathcal{O}(\epsilon)$ current suffices for the NNLO soft function, as
observed in~\cite{Bell:2026pou}. The $\mathcal{O}(\epsilon^2)$ imaginary part,
not available so far, is needed for the individual tripoles, but drops out of
their sum. Likewise, at N$^3$LO the individual terms of the square of
$J^{(1)}$ with a massless $k$ require $g^{(1)}_{ij}$ through
$\mathcal{O}(\epsilon^4)$. For their sum the argument above gives
$\mathcal{O}(\epsilon^3)$. However, this cancellation has not yet been verified by an
explicit calculation.

Renormalization does not change these orders. At N$^3$LO, the renormalization
of the coupling and the soft function multiplies the real--virtual
contribution of $\mathcal{O}(\alpha_s^2)$ by counterterms with poles of order
at most $1/\epsilon^2$~\cite{Bell:2026pou}, i.e.\ by a factor with $a\le2$.
As for the square of $J^{(1)}$, this requires $g^{(1)}_{ij}$ through
$\mathcal{O}(\epsilon^3)$ after the sum over the legs, and through
$\mathcal{O}(\epsilon^4)$ for the individual terms. All required coefficients, and any
higher ones, follow from the results of sec.~\ref{sec:masters}, in both the
real and the imaginary part.

\paragraph{Outline}
In sec.~\ref{sec:current} we recall the representation of the one-loop soft current for two massive
emitters in terms of five master integrals. We also introduce the kinematic
variables and the normalization of the master integrals used in the
calculation. In sec.~\ref{sec:masters} we present the differential equations obeyed by
the five integrals in canonical form and integrate them from threshold along
lines of fixed emission angle. Solved order by order, the equations give an
explicit formula for the coefficients of every order in $\epsilon$, in terms of
Goncharov polylogarithms of a single argument. Solved at fixed $\epsilon$, the
same equations give $M_3$ in closed form in $d$ dimensions. The relevant integrals for this evaluation can be found in app.~\ref{app:integrals}. Sec.~\ref{sec:results}
presents the results for $M_3$ and for the current, explicitly through
$\mathcal{O}(\epsilon^2)$ and as numerical benchmarks through
$\mathcal{O}(\epsilon^4)$. The complete expressions through
$\mathcal{O}(\epsilon^4)$ are provided as ancillary files.
Sec.~\ref{sec:checks} describes our checks, and
sec.~\ref{sec:conclusions} contains our conclusions.

%%%%%%%%%%%%%%%%%%%%%%%%%%%%%%%%%%%%%%%%
\section{The one-loop current for two massive emitters}
\label{sec:current}
%%%%%%%%%%%%%%%%%%%%%%%%%%%%%%%%%%%%%%%%

\subsection{The current in terms of master integrals}

\begin{figure*}
\begin{center}
\begin{picture}(410,150)(0,-20)
\SetWidth{1.}
\SetOffset(20,0)
\Line[double,sep=2.5](0,64)(70,128)
\Line[double,sep=2.5](0,64)(70,0)
\SetColor{Blue}
\Gluon(0,64)(45.5,64){2}{7}
\Gluon(45.5,22.4)(45.5,64){2}{7}
\Gluon(45.5,64)(80,84){2}{6}
\LongArrow(58.9,64.8)(74.5,73.8)
\Text(84,86)[l]{$q$}
\Vertex(45.5,64){1.5}
\SetColor{Black}
\LongArrow(18,70)(36,70)
\Text(27,74)[lb]{$k+q$}
\LongArrow(53,52)(53,30)
\Text(57,41)[l]{$k$}
\LongArrow(26.1,29.3)(3,50.4)
\Text(10.5,35.5)[rt]{$k-p_j$}
\LongArrow(60.7,18)(72.6,7.1)
\Text(76,9)[l]{$p_j$}
\LongArrow(60.7,110)(72.6,120.9)
\Text(76,119)[l]{$p_i$}
\Vertex(45.5,22.4){1.5}
\Vertex(0,64){2.5}
\Text(35,-12)[c]{$M_1$}
%
% ================= M_2 = 1/( [k^2] [p_i.(k+q)] [-p_j.k] ) =================
\SetOffset(165,0)
\Line[double,sep=2.5](0,64)(70,128)
\Line[double,sep=2.5](0,64)(70,0)
\SetColor{Blue}
\Gluon(45.5,22.4)(45.5,105.6){2}{13}
\Gluon(45.5,105.6)(85,95){2}{6}
\LongArrow(55.8,96.6)(73.5,91.9)
\Text(89,95)[l]{$q$}
\SetColor{Black}
\LongArrow(53,80)(53,48)
\Text(57,64)[l]{$k$}
\LongArrow(3,77.6)(26.1,98.7)
\Text(10.5,92.6)[rb]{$k+q+p_i$}
\LongArrow(26.1,29.3)(3,50.4)
\Text(10.5,35.5)[rt]{$k-p_j$}
\LongArrow(60.7,18)(72.6,7.1)
\Text(76,9)[l]{$p_j$}
\LongArrow(60.7,110)(72.6,120.9)
\Text(76,119)[l]{$p_i$}
\Vertex(45.5,22.4){1.5}
\Vertex(45.5,105.6){1.5}
\Vertex(0,64){2.5}
\Text(35,-12)[c]{$M_2$}
%
% ================= M_3 = 1/( [k^2] [(k+q)^2] [p_i.(k+q)] [-p_j.k] ) =================
\SetOffset(310,0)
\Line[double,sep=2.5](0,64)(70,128)
\Line[double,sep=2.5](0,64)(70,0)
\SetColor{Blue}
\Gluon(45.5,105.6)(45.5,64){2}{7}
\Gluon(45.5,64)(45.5,22.4){2}{7}
\Gluon(45.5,64)(85,64){2}{6}
\LongArrow(58,71)(78,71)
\Text(89,64)[l]{$q$}
\Vertex(45.5,64){1.5}
\SetColor{Black}
\LongArrow(53,100)(53,78)
\Text(57,89)[l]{$k+q$}
\LongArrow(53,50)(53,28)
\Text(57,39)[l]{$k$}
\LongArrow(3,77.6)(26.1,98.7)
\Text(10.5,92.6)[rb]{$k+q+p_i$}
\LongArrow(26.1,29.3)(3,50.4)
\Text(10.5,35.5)[rt]{$k-p_j$}
\LongArrow(60.7,18)(72.6,7.1)
\Text(76,9)[l]{$p_j$}
\LongArrow(60.7,110)(72.6,120.9)
\Text(76,119)[l]{$p_i$}
\Vertex(45.5,22.4){1.5}
\Vertex(45.5,105.6){1.5}
\Vertex(0,64){2.5}
\Text(35,-12)[c]{$M_3$}
\SetOffset(0,0)
\end{picture}
\end{center}
\caption{Topologies underlying the master integrals $M_1$, $M_2$ and $M_3$. Double lines denote the
heavy quarks $i$ and $j$, and (blue) curly lines indicate the soft gluons.\label{fig:MIs}}
\end{figure*}
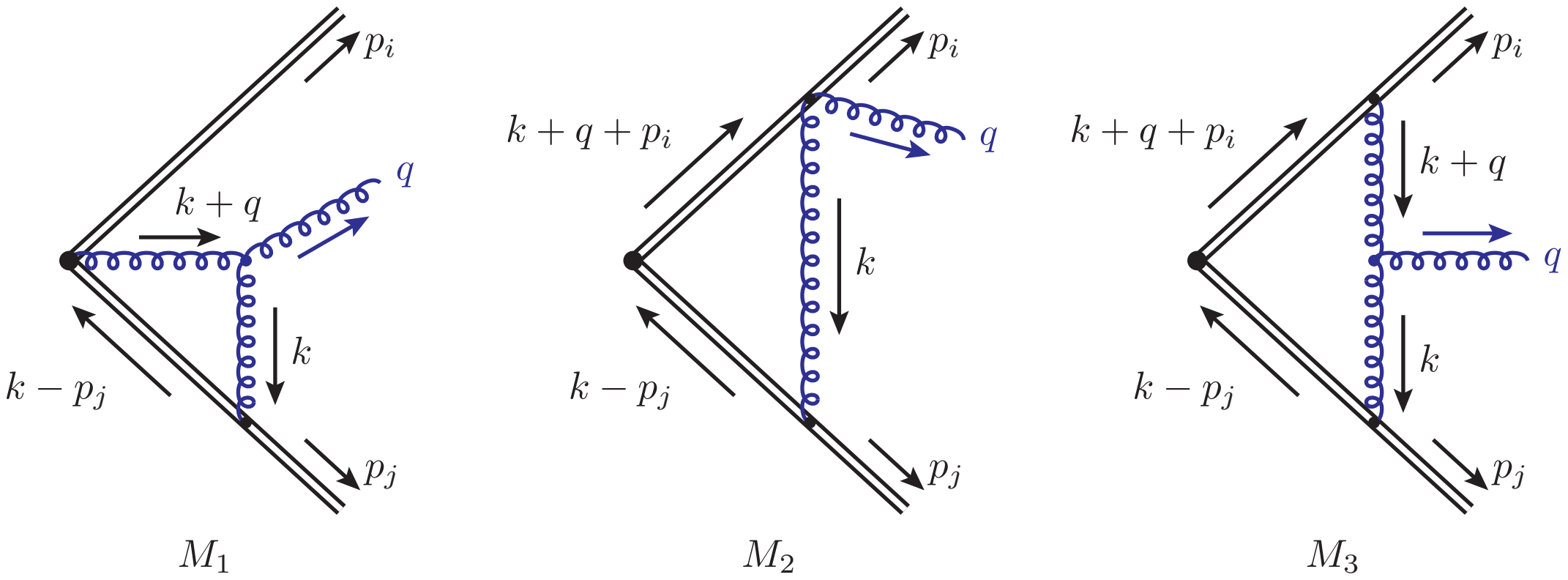

For two massive partons, $p_i^2=m_i^2$ and $p_j^2=m_j^2$, the function
$g^{(1)}_{ij}$ of eq.~\eqref{eq:oneloop} reads~\cite{Bierenbaum:2011gg}
\begin{align}
g^{(1)}_{ij} &= a_S^b\mu^{2\epsilon}\, \frac{p_i\cdot p_j}{D_{ij}}\,
\Bigg\{ (p_i\cdot q)(p_j\cdot q) \nonumber\\
&\qquad\times\left[(p_j\cdot q)M_1 + (p_i\cdot q)\hat{M}_1\right] \nonumber\\
&\quad + \tfrac{1}{2}(p_j\cdot q)\left[(p_i\cdot p_j)(p_i\cdot q) - m_i^2(p_j\cdot q)\right] M_2 \nonumber \\
&\quad + \tfrac{1}{2}(p_i\cdot q)\left[(p_i\cdot p_j)(p_j\cdot q) - m_j^2(p_i\cdot q)\right] \hat{M}_2 \nonumber\\
&\quad + \left[ (p_i\cdot p_j)(p_i\cdot q)(p_j\cdot q) - m_i^2(p_j\cdot q)^2 \right.\nonumber\\
&\qquad \left. - m_j^2(p_i\cdot q)^2\right]
 \frac{(p_i\cdot q)(p_j\cdot q)}{p_i\cdot p_j}\, M_3 \Bigg\}\,,
\label{eq:gij}\\
D_{ij} &= m_i^2(p_j\cdot q)^2-2(p_i\cdot p_j)(p_i\cdot q)(p_j\cdot q) \nonumber\\
&\quad + m_j^2(p_i\cdot q)^2\,, \nonumber
\end{align}
where $a_S^b=\alpha_s^b S_\epsilon/(2\pi)$, $S_\epsilon=(4\pi)^\epsilon
e^{-\epsilon\gamma_E}$, $\alpha_s^b$ is the bare coupling, and $M_1$, $M_2$, $M_3$
are the master integrals
\begin{align}
M_1 &= \Phi(\epsilon) \!\int\!\frac{d^dk}{i(2\pi)^d}\,\frac{1}{[k^2][(k+q)^2][-p_j\cdot k]} \, , \nonumber \\
M_2 &= \Phi(\epsilon) \!\int\!\frac{d^dk}{i(2\pi)^d}\,\frac{1}{[k^2][p_i\cdot (k+q)][-p_j\cdot k]}\,, \label{eq:MBCM}\\
M_3 &= \Phi(\epsilon) \!\int\!\frac{d^dk}{i(2\pi)^d}\,\frac{1}{[k^2][(k+q)^2]} \nonumber\\
&\qquad\times\frac{1}{[p_i\cdot (k+q)][-p_j\cdot k]} \, , \nonumber
\end{align}
where a $+i\delta$ prescription is understood in every propagator, and
\begin{equation}
\Phi(\epsilon)=8\pi^2\,(4\pi)^{-\epsilon}\,e^{\epsilon\gamma_E}\,.
\end{equation}
The integrals $\hat{M}_1$ and $\hat{M}_2$ are obtained from $M_1$ and $M_2$ by
exchanging $p_i\leftrightarrow p_j$. The shift $k\to-k-q$ maps the integrand of
$M_3$ into its image under $p_i\leftrightarrow p_j$. Hence, $M_3$ is symmetric
under this exchange. The three topologies are shown in
fig.~\ref{fig:MIs}. Eq.~\eqref{eq:MBCM} defines the
first of the two normalizations of the master integrals used in this paper. It
coincides with the one of~\cite{Bierenbaum:2011gg}.

\subsection{Kinematic variables}

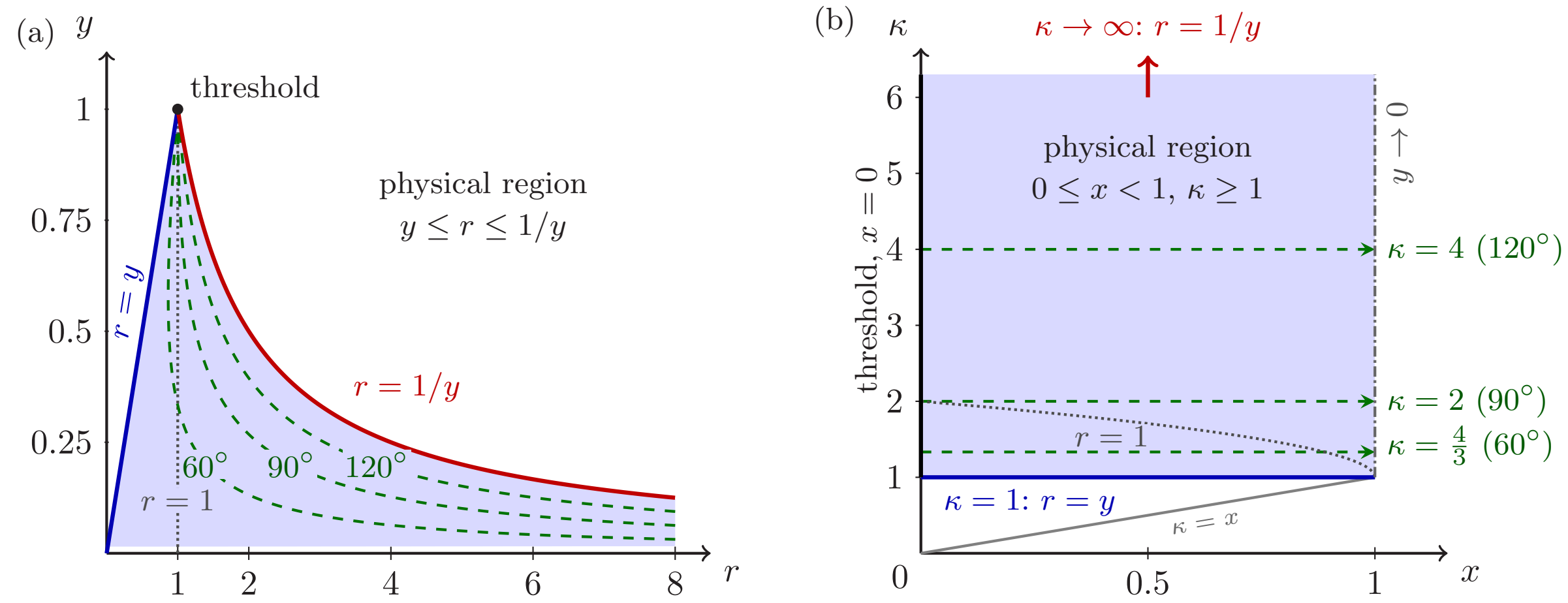
\begin{figure*}[t]
\centering
\begin{tikzpicture}[x=0.72cm,y=4.5cm]
% ---------------- left panel: (r, y) ----------------
\draw[->,thick] (0,0) -- (8.5,0) node[below right] {$r$};
\draw[->,thick] (0,0) -- (0,1.13) node[above left] {$y$};
\foreach \x/\lab in {1/1,2/2,4/4,6/6,8/8} {\draw (\x,0.015) -- (\x,-0.015) node[below] {\(\lab\)};}
\foreach \yy/\lab in {0.25/{0.25},0.5/{0.5},0.75/{0.75},1/{1}} {\draw (0.03,\yy) -- (-0.03,\yy) node[left] {\(\lab\)};}
\fill[blue!15] plot[smooth,domain=0.015:1,samples=100] ({\x},{\x}) -- plot[smooth,domain=1:0.015,samples=250] ({min(1/\x,8)},{\x}) -- cycle;
% line r = 1
\draw[densely dotted,thick,black!70] (1,0) -- (1,1);
% rays of fixed kappa: r = (kappa - 1 + y^2)/(kappa y), cut at r = 8
\foreach \k/\ymin in {1.33333/0.031342,2/0.062746,4/0.094026}
  {\draw[dashed,thick,green!45!black] plot[smooth,variable=\t,domain=\ymin:1,samples=160] ({(\k-1+\t*\t)/(\k*\t)},{\t});}
\draw[very thick,blue!70!black] (0,0) -- (1,1);
\draw[very thick,red!75!black] plot[smooth,domain=1:8,samples=250] ({\x},{1/\x});
\fill (1,1) circle[radius=1.6pt];
\node[above right,font=\small] at (1,1) {threshold};
\node[blue!70!black,rotate=81,anchor=south,fill=white,inner sep=1pt,font=\small] at (0.52,0.56) {$r=y$};
\node[red!75!black,above right,font=\small] at (3.3,0.31) {$r=1/y$};
\node[green!35!black,font=\scriptsize,fill=blue!15,inner sep=0.6pt] at (1.40,0.20) {$60^\circ$};
\node[green!35!black,font=\scriptsize,fill=blue!15,inner sep=0.6pt] at (2.60,0.20) {$90^\circ$};
\node[green!35!black,font=\scriptsize,fill=blue!15,inner sep=0.6pt] at (3.80,0.20) {$120^\circ$};
\node[black!70,font=\scriptsize,fill=blue!15,inner sep=0.5pt] at (1,0.12) {$r=1$};
\node[align=center,font=\small] at (5.3,0.78) {physical region\\[1pt]$y\le r\le1/y$};
\node[font=\small] at (-1.0,1.17) {(a)};
% ---------------- right panel: (x, kappa) ----------------
\begin{scope}[xshift=8.25cm,x=4.6cm,y=0.77cm]
\draw[->,thick] (0,0) -- (1.16,0) node[below right] {$x$};
\draw[->,thick] (0,0) -- (0,6.65) node[above left] {$\kappa$};
\foreach \x/\lab in {0.5/{0.5},1/{1}} {\draw (\x,0.08) -- (\x,-0.08) node[below] {\(\lab\)};}
\node[below left] at (0,0) {$0$};
\foreach \k in {1,2,3,4,5,6} {\draw (0.012,\k) -- (-0.012,\k) node[left] {\(\k\)};}
\fill[blue!15] (0,1) rectangle (1,6.3);
% singular line kappa = x (letter kappa - x), outside the physical region
\draw[gray,thick] (0,0) -- (1,1);
\node[gray!80!black,rotate=9.5,below,font=\footnotesize] at (0.62,0.62) {$\kappa=x$};
% rays of fixed kappa: horizontal, integrated from the threshold line x = 0
\foreach \k in {1.33333,2,4}
  {\draw[dashed,thick,green!45!black,->,>=stealth] (0,\k) -- (1,\k);}
\node[green!35!black,font=\scriptsize,right] at (1.0,1.42) {$\kappa=\tfrac43$ $(60^\circ)$};
\node[green!35!black,font=\scriptsize,right] at (1.0,2) {$\kappa=2$ $(90^\circ)$};
\node[green!35!black,font=\scriptsize,right] at (1.0,4) {$\kappa=4$ $(120^\circ)$};
% line r = 1:  kappa = 1 + sqrt(1 - x)
\draw[densely dotted,thick,black!70] plot[smooth,domain=0:1,samples=120] ({\x},{1+sqrt(1-\x)});
\node[black!70,font=\scriptsize,fill=blue!15,inner sep=0.5pt] at (0.42,1.54) {$r=1$};
% boundaries
\draw[very thick,blue!70!black] (0,1) -- (1,1);
\node[blue!70!black,font=\small,below] at (0.24,1.0) {$\kappa=1$: $r=y$};
\draw[very thick,black] (0,1) -- (0,6.3);
\node[rotate=90,font=\small] at (-0.115,3.6) {threshold, $x=0$};
\draw[thick,densely dashdotted,black!60] (1,1) -- (1,6.3);
\node[rotate=90,font=\scriptsize,below,black!70] at (1,5.4) {$y\to0$};
\draw[->,very thick,red!75!black] (0.5,6.0) -- (0.5,6.55);
\node[red!75!black,font=\small,above] at (0.5,6.55) {$\kappa\to\infty$: $r=1/y$};
\node[align=center,font=\small,fill=blue!15,inner sep=1pt] at (0.5,5.05) {physical region\\[1pt]$0\le x<1$, $\kappa\ge1$};
\node[font=\small] at (-0.19,7.0) {(b)};
\end{scope}
\end{tikzpicture}
\caption{Physical region in the variables $y$ and $r$ of eq.~\eqref{eq:kin}
(a) and in the variables $x$ and $\kappa$ of eq.~\eqref{eq:xk} (b). In (a),
the region is $0<y\le1$, $y\le r\le1/y$. In (b), it is the strip $0\le x<1$,
$\kappa\ge1$, and the boundary $r=1/y$ corresponds to
$\kappa\to\infty$. Dashed: rays of fixed emission angle, $\theta=60^\circ$, $90^\circ$ and $120^\circ$
($\kappa=4/3$, $2$ and $4$), which
start at the threshold point $y=r=1$, i.e.\ on the line $x=0$, and along which
the differential equations are integrated. Dotted: the line $r=1$, invariant
under the exchange~\eqref{eq:swap}. In (b), the gray line $\kappa=x$ and the
horizontal axis $\kappa=0$ are singular lines of the differential equations outside the
physical region; the boundaries $x=0$, $x=1$ and $\kappa=1$ are singular
lines as well.\label{fig:physreg}}
\end{figure*}

Eq.~\eqref{eq:gij}, with $m^2_{i,j}=p^2_{i,j}$, is homogeneous of
degree zero in $p_i$ and $p_j$ separately. The current therefore depends on
the hard momenta only through the velocities $v_{i,j}=p_{i,j}/m_{i,j}$, with
\mbox{$v_{i,j}^2=1$}. We set $m_i=m_j=1$, i.e.\ $p_{i,j}=v_{i,j}$. The results hold
for arbitrary, also unequal, masses. The kinematics is
described by one dimensionful parameter, $Q$, and two dimensionless variables, $r$ and $y$:
\begin{equation}
\begin{gathered}
    Q = v_j\cdot q \, ,
    \qquad r = \frac{v_i\cdot q}{v_j\cdot q} \, ,  \\
    v_i\cdot v_j = \frac{1+y^2}{2y}\,,\quad 0<y\le 1\,.
\end{gathered}
    \label{eq:kin}
\end{equation}
The variable $y$ is related to the relative velocity $\beta$ of the two heavy
quarks. In the rest frame of quark $j$, $v_j=(1,\vec{0})$ and
$v_i=\gamma(1,\beta\hat{n})$, where $\hat{n}$ is the unit vector along the
direction of motion of quark $i$, $\gamma=1/\sqrt{1-\beta^2}$, and
\begin{equation}
 y=\sqrt{\frac{1-\beta}{1+\beta}} \, .
\end{equation}
In the same frame
\begin{equation}
r=\frac{1-\beta\cos\theta}{\sqrt{1-\beta^2}}\, ,
\end{equation} 
with $\theta$ the angle between the
gluon and quark $i$. The physical region is therefore
\begin{equation}
 y \le r \le \frac{1}{y} \, ,
 \label{eq:physreg}
\end{equation}
as shown in fig.~\ref{fig:physreg}. Threshold, $\beta=0$, corresponds to $y=1$,
which forces $r=1$. The exchange \mbox{$p_i\leftrightarrow p_j$} acts on the
variables~\eqref{eq:kin} as
\begin{equation}
(y,\,r,\,Q)\ \longmapsto\ (y,\,1/r,\,rQ)\,.
\label{eq:swap}
\end{equation}

\paragraph{Variables for the differential equations}

As will be described in sec.~\ref{sec:boundary} below, we integrate the differential equations starting from threshold, where the
boundary values are known exactly in $\epsilon$. In
the variables $y$ and $r$ the threshold is a single point. It is convenient to use variables in which the threshold becomes a line, from which
every point of the physical region can be reached along a path of integration.
These variables are\footnote{Note that our variable $x$ does not correspond to the $x$ used in~\cite{Bierenbaum:2011gg}, which is our $y$.}
\begin{equation}
\begin{gathered}
x=1-y^2=\frac{2\beta}{1+\beta}\,,\\
\kappa=\frac{1-y^2}{1-y\,r}=\frac{1}{\cos^2(\theta/2)}\,,
\end{gathered}
\label{eq:xk}
\end{equation}
with inverse
\begin{equation}
y=\sqrt{1-x}\,,\qquad r=\frac{\kappa-x}{\kappa\sqrt{1-x}}\,.
\label{eq:xkinverse}
\end{equation}
 The
variable $x$ depends only on the relative velocity of the heavy quarks, and
$\kappa$ on the emission angle $\theta$ of the gluon in the rest frame of
quark~$j$. In the new variables, the physical region~\eqref{eq:physreg} becomes the strip
\begin{equation}
0\le x<1\,,\qquad \kappa\ge1\,,
\label{eq:physregxk}
\end{equation}
shown in fig.~\ref{fig:physreg}. Specifically, the threshold is mapped onto the line $x=0$. Its
points correspond to the directions $\kappa$ from which the threshold is
approached. We call the lines of fixed $\kappa$, i.e.\ of fixed emission angle,
rays. Emission along the direction of quark $i$ ($\theta=0$, $r=y$) corresponds to $\kappa=1$.
Emission opposite to it ($\theta=\pi$, $r=1/y$) corresponds to
$\kappa\to\infty$, so this boundary is reached only as a limit. The
high-energy limit $y\to0$ ($\beta\to1$) corresponds to $x\to1$. It is
approached but never reached for a finite quark mass. The
exchange~\eqref{eq:swap} acts as
\begin{equation}
\kappa\ \longmapsto\ \frac{\kappa-x}{\kappa-1}\,.
\label{eq:swapxk}
\end{equation}

\subsection{Normalization used in the calculation}

For the calculation we use a second normalization of the master integrals,
\begin{equation}
\begin{gathered}
\begin{aligned}
\Mc_1 &= N_\epsilon\, Q\, M_1\,, &\qquad \Mch_1 &= N_\epsilon\, rQ\, \hat{M}_1\,, \\
\Mc_2 &= N_\epsilon\, M_2\,, & \Mch_2 &= N_\epsilon\, \hat{M}_2\,, \\
\Mc_3 &= N_\epsilon\, r Q^2 \, M_3\,, & &
\end{aligned}\\
N_\epsilon = \bigl[(2v_i\cdot q)(2v_j\cdot q)\bigr]^{\epsilon}=\bigl(4rQ^2\bigr)^{\epsilon}\,.
\end{gathered}
\label{eq:Mcal}
\end{equation}
The factors $Q=v_j\cdot q$ for $M_1$, $rQ=v_i\cdot q$ for $\hat M_1$ and
$rQ^2=(v_i\cdot q)(v_j\cdot q)$ for $M_3$ compensate the mass dimension of the
integrals, up to a power $-2\epsilon$. The integrals $M_2$ and $\hat M_2$ need no such
factor. The common factor $N_\epsilon$, of mass dimension $2\epsilon$, then
makes all five integrals dimensionless, so that they depend on $y$ and $r$
only. The scale $2v_\ell\cdot q$ in $N_\epsilon$, with $\ell\in\{i,j\}$, rather
than $v_\ell\cdot q$, removes all powers of $\log 2$ from the expansion in
$\epsilon$. Since $N_\epsilon$ is common to all five integrals,
any linear combination of them can be assembled in this normalization and
$N_\epsilon$ restored at the end. Under the exchange~\eqref{eq:swap},
\begin{equation}
\begin{gathered}
\Mc_3(y,1/r)=\Mc_3(y,r)\,,\\
\Mc_2(y,1/r)=\Mch_2(y,r)\,,\\
\Mc_1(y,1/r)=\Mch_1(y,r)\,.
\end{gathered}
\label{eq:symmetry}
\end{equation}

%%%%%%%%%%%%%%%%%%%%%%%%%%%%%%%%%%%%%%%%%%%%
%%%%%%%%%%%%%%%%%%%%%%%%%%%%%%%%%%%%%%%%%%%%%%%%%%%%%%%%%

\noindent
Inserting eq.~\eqref{eq:Mcal} into eq.~\eqref{eq:gij}, the function
$g^{(1)}_{ij}$ takes the form
\begin{equation}
\begin{split}
g^{(1)}_{ij} = R_{ij}+i\pi I_{ij} &= -\frac{1}{2}\,a_S^b\left[\frac{\mu^2}{(2v_i\cdot q)(2v_j\cdot q)}\right]^{\epsilon}\\
&\quad\times\sum_{n=-2}^{\infty}\epsilon^n\Bigl(R^{(n)}_{ij}+i\pi\, I^{(n)}_{ij}\Bigr)\,,
\end{split}
\label{eq:gRI}
\end{equation}
where the overall factor $-1/2$ follows the convention of~\cite{Czakon:2018iev},
so that $R^{(-2)}_{ij}=1$. The coefficients $R^{(n)}_{ij}$ and $I^{(n)}_{ij}$
are real functions of $y$ and $r$ only, or equivalently of $x$ and $\kappa$.
The variable $y$ does not depend on $q$, and $r$ is a ratio of two scalar
products linear in $q$. Neither changes when $q$ is rescaled, i.e.\ when the
energy of the gluon changes at fixed direction. The dependence on the energy of
the gluon is therefore entirely in the prefactor of eq.~\eqref{eq:gRI}.
The coefficients are given by the $\epsilon$-expansion of
\begin{align}
&\sum_{n=-2}^{\infty}\epsilon^n\Bigl(R^{(n)}_{ij}+i\pi\, I^{(n)}_{ij}\Bigr)
= \frac{1+y^2}{(r-y)(1-ry)}\nonumber\\
&\quad\times\Bigg\{ r\,\bigl(\Mc_1 + \Mch_1\bigr)
 + \frac{r-2y+ry^2}{4y}\,\Mc_2 \nonumber\\
&\qquad + \frac{r(1-2ry+y^2)}{4y}\,\Mch_2 \nonumber\\
&\qquad - \frac{2y(1+r^2)-r(1+y^2)}{1+y^2}\,\Mc_3\Bigg\}\,.
\label{eq:GinMcal}
\end{align}
All the coefficients in eq.~\eqref{eq:GinMcal} are real, so the real and
imaginary parts of the master integrals do not mix. The prefactor in
eq.~\eqref{eq:gRI} is real as well. Hence $R_{ij}$ and $I_{ij}$ of
eq.~\eqref{eq:RIdef} are obtained from eq.~\eqref{eq:gRI} by keeping the terms
$R^{(n)}_{ij}$ and $I^{(n)}_{ij}$, respectively.

Ref.~\cite{Czakon:2018iev} uses the same overall factor $-1/2$, but a
different prefactor,
\begin{equation}
\left[\frac{2(p_i\cdot p_j)\,\mu^2}{(2p_i\cdot q)(2p_j\cdot q)}\right]^{\epsilon}
=\left(\frac{\mu^2e_{ij}}{2}\right)^{\epsilon},
\end{equation}
which is also used in the soft function of~\cite{Bell:2026pou}. The
time-like coefficients of~\cite{Czakon:2018iev}, which we denote by
$R^{(n)[\mathrm{TL}]}_{ij}$ and $I^{(n)[\mathrm{TL}]}_{ij}$, follow from
\begin{equation}
\begin{split}
&\sum_n\epsilon^n\Bigl(R^{(n)[\mathrm{TL}]}_{ij}+i\pi I^{(n)[\mathrm{TL}]}_{ij}\Bigr)\\
&\quad=\left(\frac{y}{1+y^2}\right)^{\epsilon}\sum_n\epsilon^n\Bigl(R^{(n)}_{ij}+i\pi I^{(n)}_{ij}\Bigr)\,.
\end{split}
\label{eq:toBCM}
\end{equation}
Eq.~\eqref{eq:toBCM} is used in sec.~\ref{sec:checks} for the comparison
with the published coefficients.
We keep the prefactor of eq.~\eqref{eq:gRI}, because the factor
$(y/(1+y^2))^\epsilon$ would introduce powers of $\log(1+y^2)=\log(2-x)$. This logarithm
corresponds to the letter ``$2$'', which lies outside the alphabet described in
sec.~\ref{sec:Goncharov} below. In~\cite{Bierenbaum:2011gg} the
overall factor $-1/2$ is included in the coefficients.

%%%%%%%%%%%%%%%%%%%%%%%%%%%%%%%%%%%%%%%%%%%%%%%%%
\section{The master integrals}
\label{sec:masters}
%%%%%%%%%%%%%%%%%%%%%%%%%%%%%%%%%%%%%%%%%%%%%%%%%

\subsection{Goncharov polylogarithms}
\label{sec:Goncharov}

We express the master integrals in terms of Goncharov polylogarithms (GPLs),
defined by the iterated integrals~\cite{Goncharov:1998kja,Goncharov:2001iea}
\begin{equation}
\begin{gathered}
G(a_1,\dots,a_n;z)=\int_0^z\frac{dt}{t-a_1}\,G(a_2,\dots,a_n;t)\,,\\
G(\,;z)=1\,,\qquad G(0^n;z)=\frac{\log^n z}{n!}\,.
\end{gathered}
\label{eq:GPL}
\end{equation}
The ordered list $(a_1,\dots,a_n)$ is the word of the GPL, its entries are
the letters, and their number $n$ is the weight. We write $0^n$ for the word of
$n$ zeros. Our results involve GPLs of the
single argument $x$ of eq.~\eqref{eq:xk}, with letters from the alphabet
$\{0,1,\kappa\}$. At each order in $\epsilon$, $\Mc_1$, $\Mch_1$ and $\Mc_3$
are linear combinations of these GPLs with constant coefficients. Each
coefficient is a rational number or a rational linear combination of products
of $i\pi$ and zeta values. The coefficient of $\epsilon^n$ has uniform weight
$n+2$, counting $\pi$ as weight one and $\zeta_k$ as weight $k$. We call
functions of this form pure. The integrals
$\Mc_2$ and $\Mch_2$ have the same form, up to the overall factor $y/(1 - y^2)$. In the current, the coefficients of the GPLs are in addition
rational functions of $r$ and $y$, see eq.~\eqref{eq:GinMcal}. GPLs of the same argument with different words are linearly independent over rational functions, so the representation is unique.

In the physical region, eq.~\eqref{eq:physregxk}, no letter lies on the
integration path $[0,x]$, and every GPL is real. The GPLs are regular on the
boundaries $\kappa=1$ and $\kappa\to\infty$, i.e.\ $r=y$ and $r=1/y$. For
$\kappa\to\infty$ every GPL with a letter $\kappa$ vanishes. Logarithmic
singularities arise only at threshold and in the high-energy limit. At
threshold, $x\to0$, the endpoint of the integration path approaches the letter
``$0$''. In the high-energy limit, $x\to1$, it approaches the letter ``$1$''.

\subsection{The master integrals $\Mc_1$, $\Mch_1$, $\Mc_2$ and $\Mch_2$}
\label{sec:closedforms}

The master integrals $\Mc_1$, $\Mch_1$, $\Mc_2$, $\Mch_2$ are known in closed
form~\cite{Bierenbaum:2011gg}. In the normalization~\eqref{eq:Mcal} they read
\begin{align}
\Mc_1 &= \frac{\Geps}{4\epsilon^2}\; r^{\epsilon}\, e^{2i\pi\epsilon}\,,
\qquad
\Mch_1 = \frac{\Geps}{4\epsilon^2}\; r^{-\epsilon}\, e^{2i\pi\epsilon}\,,
\label{eq:M1closed}\\
\Mc_2 &= -\frac{y\,\Geps\,r^{-\epsilon}}{(1-y^2)\,\epsilon^2}\biggl[e^{2i\pi\epsilon}(1-y^2)\nonumber\\
&\qquad\times{}_2F_1(1,1-\epsilon;1+\epsilon;y^2) \nonumber\\
&\quad-\frac{\Gamma(1+\epsilon)\Gamma(1-2\epsilon)}{\Gamma(1-\epsilon)}\left(\frac{1-y^2}{y}\right)^{2\epsilon}\biggr],
\label{eq:M2closed}
\end{align}
and $\Mch_2$ is obtained from $\Mc_2$ by replacing $r^{-\epsilon}\to
r^{\epsilon}$. Here
\begin{equation}
\Geps = e^{\epsilon\gamma_E}\,\Gamma(1-\epsilon)\,\Gamma(1+2\epsilon)\,. \label{eq:Gammaep}
\end{equation}

The hypergeometric function in eq.~\eqref{eq:M2closed}, with argument
$y^2=1-x$, can be written in terms of $x$, using the standard connection
formula between the arguments $z$ and $1-z$, as
\begin{equation}
\begin{gathered}
\begin{aligned}
&(1-y^2)\,{}_2F_1(1,1-\epsilon;1+\epsilon;y^2)\\
&\qquad=h(x)+C_\epsilon\,x^{2\epsilon}(1-x)^{-\epsilon}\,,
\end{aligned}\\
h(x)=\frac{\epsilon \, x}{2\epsilon-1}\;{}_2F_1(1,1-\epsilon;2-2\epsilon;x)\,,\\
C_\epsilon=\frac{\Gamma(1+\epsilon)\Gamma(1-2\epsilon)}{\Gamma(1-\epsilon)}\,.
\end{gathered}
\label{eq:connection}
\end{equation}
The rescaled integrals
\begin{equation}
\Mc_2'=\frac{1-y^2}{y}\,\Mc_2\,,\qquad \Mch_2'=\frac{1-y^2}{y}\,\Mch_2\,,
\end{equation}
which are pure functions
(see sec.~\ref{sec:Goncharov}), therefore become
\begin{equation}
\begin{split}
\Mc_2'&=-\frac{\Geps\,r^{-\epsilon}}{\epsilon^2}\Bigl[e^{2i\pi\epsilon}\,h(x)\\
&\qquad+\bigl(e^{2i\pi\epsilon}-1\bigr)\,C_\epsilon\,x^{2\epsilon}(1-x)^{-\epsilon}\Bigr]\,,
\end{split}
\label{eq:M2new}
\end{equation}
and the integral $\Mch_2'$ is obtained from eq.~\eqref{eq:M2new}
by replacing the factor $r^{-\epsilon}$, which contains the entire dependence
on $r$, with $r^{\epsilon}$. Since $h(x)=\mathcal{O}(x)$, the term
proportional to $x^{2\epsilon}$ is the only part of $\Mc_2'$ that survives at
threshold. Divided by $(1-y^2)/y=2\beta+\mathcal{O}(\beta^3)$, this determines the Coulomb singularity $\propto 1/\beta$ of $\Mc_2$, and likewise for $\Mch_2$.

\subsection{Differential equations}
\label{sec:diffeq}

Using integration-by-parts identities~\cite{Chetyrkin:1981qh,Tkachov:1981wb},
as implemented in \texttt{LiteRed}~\cite{Lee:2012cn,Lee:2013mka}, we reduce the
derivatives of $\Mc_3$ with respect to $y$ and $r$ to linear combinations of
the five master integrals, with coefficients rational in $y$ and $r$. Together with the derivatives of the
closed forms~\eqref{eq:M1closed} and~\eqref{eq:M2closed}, they form a closed
system for the five integrals. In the basis
\begin{equation}
\vec f=(\Mc_1,\Mch_1,\Mc_2',\Mch_2',\Mc_3)\,,
\label{eq:basis}
\end{equation}
the system is in canonical form~\cite{Henn:2013pwa}. In the variables
$x$ and $\kappa$ of eq.~\eqref{eq:xk} it reads
\begin{equation}
\begin{aligned}
d\vec f=\epsilon\,\bigl[&A_0\,d\log x+A_1\,d\log(1-x)\\
&+A_\kappa\,d\log(\kappa-x)+B_0\,d\log\kappa\\
&+B_1\,d\log(\kappa-1)\bigr]\,\vec f\,,
\end{aligned}
\label{eq:alphabet}
\end{equation}
with the constant rational matrices given in tab.~\ref{tab:matrices}. Note that the
arguments of the logarithms are linear in $x$ and $\kappa$.

\begin{table*}[t]
\caption{Matrices of the canonical system~\eqref{eq:alphabet} in the basis~\eqref{eq:basis}.\label{tab:matrices}}
\centering
$\displaystyle
\begin{gathered}
A_0=\begin{pmatrix}0&0&0&0&0\\0&0&0&0&0\\0&0&2&0&0\\0&0&0&2&0\\-2&-2&0&0&2\end{pmatrix},\qquad
A_1=\begin{pmatrix}-\tfrac12&0&0&0&0\\0&\tfrac12&0&0&0\\0&-4&-\tfrac12&0&0\\-4&0&0&-\tfrac32&0\\1&0&0&\tfrac14&-\tfrac12\end{pmatrix},\qquad
A_\kappa=\begin{pmatrix}1&0&0&0&0\\0&-1&0&0&0\\0&0&-1&0&0\\0&0&0&1&0\\0&2&0&0&-1\end{pmatrix},\\[3pt]
B_0=\begin{pmatrix}-1&0&0&0&0\\0&1&0&0&0\\0&0&1&0&0\\0&0&0&-1&0\\2&0&0&0&-1\end{pmatrix},\qquad
B_1=\begin{pmatrix}0&0&0&0&0\\0&0&0&0&0\\0&0&0&0&0\\0&0&0&0&0\\-1&-1&\tfrac14&-\tfrac14&1\end{pmatrix}.
\end{gathered}
$
\end{table*}

Along a ray with fixed value of $\kappa$, the system reduces to
\begin{equation}
\frac{\partial\vec f}{\partial x}\Big|_{\kappa}=\epsilon\,\Bigl[\frac{A_0}{x}+\frac{A_1}{x-1}+\frac{A_\kappa}{x-\kappa}\Bigr]\,\vec f\,,
\label{eq:DEx}
\end{equation}
with three singular points, $x=0$, $x=1$ and $x=\kappa$. Only the first two
lie on the boundary of the physical region. The equation in $\kappa$, which
contains the terms with $d\log\kappa$, $d\log(\kappa-1)$ and $d\log(\kappa-x)$ of eq.~\eqref{eq:alphabet}, is not needed to obtain the solution. Integrating eq.~\eqref{eq:DEx} leaves an integration
constant at each order that could depend on $\kappa$, and the equation in $\kappa$ would
determine this dependence. Here, however, the constants are the boundary values
at threshold, $x=0$, which are known and do not depend on $\kappa$
(sec.~\ref{sec:boundary}). The equation in $\kappa$ is then satisfied
automatically, and we use it as a check (sec.~\ref{sec:checks}).

\subsection{Boundary condition at threshold and solution}
\label{sec:boundary}

We integrate eq.~\eqref{eq:DEx} along the rays, starting from the threshold
line $x=0$. We further expand the functions in $\epsilon$,
\begin{equation}
\vec f=\sum_n\epsilon^n\,\vec f^{(n)}\,.
\end{equation}
At each order the integration leaves a constant vector $\vec b^{(n)}$,
\begin{align}
\vec f^{(n)}(x,\kappa)&=\vec b^{(n)}\label{eq:recursion}\\
&\quad+\sum_{a\in\{0,1,\kappa\}}A_a\int_0^x\frac{dt}{t-a}\,\vec f^{(n-1)}(t,\kappa)\,. \nonumber
\end{align}
By the definitions in eq.~\eqref{eq:GPL}, each integration prepends the letter
$a$ to the word of every GPL. For $x\to0$, every GPL vanishes except
$G(0^k;x)$. The constant $\vec b^{(n)}$ is therefore the term without $\log x$
of $\vec f^{(n)}$ at threshold, i.e.\ the constant term of its expansion in
powers of $\log x$. We collect these constants in the boundary vector
$\vec b=\sum_n\epsilon^n\,\vec b^{(n)}$, which we now determine.

At threshold, $y=r=1$, one has \mbox{$v_i\cdot v_j=1$} and hence $(v_i-v_j)^2=0$.
Since $v_i$ and $v_j$ are both future-pointing unit time-like vectors, this
implies $v_i=v_j\equiv v$. The two eikonal propagators of $M_3$ then become
linearly dependent and can be partial-fractioned,
\begin{equation}
\begin{split}
    & \frac{1}{[v \cdot (k+q)]\, [-v \cdot k]}  \\
    &\qquad = \frac{1}{v \cdot q} \biggl(\frac{1}{[v \cdot (k+q)] } +\frac{1}{ [-v \cdot k]} \biggr) \, .
\end{split}
\end{equation}
The two resulting integrals are $\hat{M}_1$ and $M_1$ at \mbox{$v_i=v_j$}, which are
equal by the shift $k\to-k-q$. Hence $M_3=2M_1/Q$ at threshold, i.e.\
\begin{equation}
    \Mc_3(y=1,r=1) = 2\,\Mc_1(r=1) = \frac{\Geps}{2\epsilon^2}\,e^{2i\pi\epsilon}
    \label{eq:threshold}
\end{equation}
to all orders in $\epsilon$, with $\Geps$ of eq.~\eqref{eq:Gammaep}.

As expected for $v_i=v_j$, where the angle $\theta$ is not defined, the values
at threshold do not depend on the direction $\kappa$ from which the threshold
is approached. The closed
forms in eqs.~\eqref{eq:M1closed} and~\eqref{eq:M2new}, with $h(0)=0$, and the threshold
value~\eqref{eq:threshold} of $\Mc_3$ then give the boundary terms
\begin{equation}
\begin{gathered}
\vec b=\bigl(b_1,\,b_1,\,b_2,\,b_2,\,2b_1\bigr)\,,\\
b_1=\frac{\Geps\,e^{2i\pi\epsilon}}{4\epsilon^2}\,,\qquad
b_2=-\frac{\Geps\,C_\epsilon\,\bigl(e^{2i\pi\epsilon}-1\bigr)}{\epsilon^2}\,,
\end{gathered}
\label{eq:bvec}
\end{equation}
to all orders in $\epsilon$. The constants $b_1$ and $b_2$ depend only on
$\epsilon$. For $\Mc_2'$ and $\Mch_2'$ the constant $b_2$ is
not a value at threshold, but the coefficient of the factor
$x^{2\epsilon}$. It does not depend on $\kappa$, because the factor
$r^{-\epsilon}(1-x)^{-\epsilon}$ that multiplies it in eq.~\eqref{eq:M2new}
tends to $1$ for $x\to0$.

The value~\eqref{eq:threshold} gives the fifth component of $\vec b$ because $\Mc_3$,
unlike $\Mc_2'$, has no term of the form $c(\kappa,\epsilon)\,x^{2\epsilon}$
in its expansion around threshold. Such a term
would vanish at $x=0$ for $\mathrm{Re}\,\epsilon>0$. Order by order in
$\epsilon$, however, it would add powers of $\log x$ and a $\kappa$-dependent
term without $\log x$. The differential equations allow such a term: the
homogeneous equation of $\Mc_3$ is solved by
\begin{equation}
\label{eq:M3:homsolution}
\biggl[\frac{(r-y)(1-ry)}{ry}\biggr]^{\epsilon}=\biggl[\frac{x^2(\kappa-1)}{\sqrt{1-x}\,\kappa(\kappa-x)}\biggr]^{\epsilon}\,,
\end{equation}
which behaves as $x^{2\epsilon}[(\kappa-1)/\kappa^2]^{\epsilon}$ at threshold. Its
absence follows from the expansion of the integrals by regions near
threshold~\cite{Beneke:1997zp}. In the region $k\sim Q$ the integrand can be expanded in $\beta$, which
gives a Taylor series in $x$.
The region $k\sim\beta Q$ gives scaleless integrals. A non-analytic
dependence on $x$ therefore arises only from the potential region, in which the
two eikonal propagators pinch. In the rest frame of quark $j$ this region has
$k^0\sim Q$ and $|\vec k|\sim Q/\beta$, i.e.\ $k^0\sim\beta\,|\vec k|$.
We first check the power counting on $\Mc_2$, whose Coulomb term is known in
closed form. In the potential region it gives $\beta^{-1+2\epsilon}$. This is
the term proportional to $x^{2\epsilon}$ in eq.~\eqref{eq:M2new}, divided by
$(1-y^2)/y\simeq2\beta$. The integral $\Mc_3$ has an additional gluon propagator,
$(k+q)^2\simeq-\vec k^{\,2}\sim Q^2/\beta^2$, which adds a factor $\beta^2$.
This gives $\beta^{1+2\epsilon}$, so the non-analytic part of $\Mc_3$ starts
at $x^{1+2\epsilon}$. The leading term of the potential region can be computed in closed form.
It gives the term $b_2\,x^{2\epsilon}$ of $\Mc_2'$ and
$-\epsilon\,b_2\,x^{1+2\epsilon}/4$ for $\Mc_3$. The expansion of our result
around threshold reproduces it,
\begin{equation}
\Mc_3=2b_1-\frac{\epsilon\,b_2}{4}\,x^{1+2\epsilon}+\mathcal{O}(x^2)\,.
\label{eq:M3threshold}
\end{equation}
The term of order $x$ comes entirely from the potential region: the
region $k\sim Q$ contributes no term of order $x$.

Iterating eq.~\eqref{eq:recursion}, each integration multiplies by one of the
matrices $A_a$ and, by eq.~\eqref{eq:GPL}, adds the corresponding letter $a$ to the GPLs.
The constants $\vec b^{(n-k)}$ of eq.~\eqref{eq:bvec} multiply GPLs
of weight $k$. Since the expansion starts at $\epsilon^{-2}$, the iteration
ends after $n+2$ steps, and the coefficient of every order in $\epsilon$ is
\begin{equation}
\begin{split}
\vec f^{(n)}&=\sum_{k=0}^{n+2}\;\sum_{a_1,\ldots,a_k\in\{0,1,\kappa\}}A_{a_1}A_{a_2}\cdots A_{a_k}\\
&\qquad\times\vec b^{(n-k)}\,G(a_1,\ldots,a_k;x)\,.
\end{split}
\label{eq:allorders}
\end{equation}
Each term of eq.~\eqref{eq:allorders} is a single GPL of argument $x$. The
representation contains no products of GPLs, and the expansion can be extended
to any order in $\epsilon$ without further integration. Summed over $n$,
eq.~\eqref{eq:allorders} gives the solution as a path-ordered exponential
acting on the boundary vector~\eqref{eq:bvec}, which is known exactly in
$\epsilon$,
\begin{equation}
\begin{split}
\vec f(x,\kappa;\epsilon)&=\mathcal P\exp\biggl[\epsilon\int_0^x dt\,\Bigl(\frac{A_0}{t}+\frac{A_1}{t-1}\\
&\qquad+\frac{A_\kappa}{t-\kappa}\Bigr)\biggr]\,\vec b(\epsilon)\,,
\end{split}
\label{eq:pathexp}
\end{equation}
where the integrals are regularized at $t=0$ as in eq.~\eqref{eq:GPL}. The
matrices are real, and so are the GPLs in the physical region
(sec.~\ref{sec:Goncharov}). The real and imaginary parts of $\vec f$ therefore
follow from those of $\vec b$, with
\begin{equation}
e^{2i\pi\epsilon}=\cos(2\pi\epsilon)+i\pi\,\frac{\sin(2\pi\epsilon)}{\pi}\,.
\end{equation}
The constants are of uniform weight and involve only $\pi$, $\zeta_3$ and
$\zeta_5$ through $\mathcal{O}(\epsilon^4)$.

\subsection{Closed form in $d$ dimensions}
\label{sec:closedM3}

The differential equations can also be solved at fixed $\epsilon$, without
expanding. The matrices of tab.~\ref{tab:matrices} are lower triangular.
Along a ray, each of the five functions therefore satisfies a first-order
linear equation, whose inhomogeneous term contains only the functions that
precede it in the basis~\eqref{eq:basis}. Such an equation is solved by one integration, for any
value of $\epsilon$.

The first four rows of the system are solved by the closed forms of
sec.~\ref{sec:closedforms}, from which they were obtained. In terms of the constants
$b_1$ and $b_2$ of eq.~\eqref{eq:bvec}, they read
\begin{equation}
\begin{gathered}
\Mc_1=b_1\,r^{\epsilon}\,,\qquad \Mch_1=b_1\,r^{-\epsilon}\,,\\
\Mc_2'=r^{-\epsilon}\,\bigl[b_2\,x^{2\epsilon}(1-x)^{-\epsilon}-4b_1\,h(x)\bigr]\,,\\
\Mch_2'=r^{\epsilon}\,\bigl[b_2\,x^{2\epsilon}(1-x)^{-\epsilon}-4b_1\,h(x)\bigr]\,.
\end{gathered}
\label{eq:M12b}
\end{equation}
In $\Mc_2'$ and $\Mch_2'$ the term with $b_2$ solves the homogeneous equation,
and the function $h$ of eq.~\eqref{eq:connection} is generated by the
inhomogeneous term,
\begin{equation}
h(x)=-\epsilon\,\frac{x^{2\epsilon}}{(1-x)^{\epsilon}}\int_0^x dt\,t^{-2\epsilon}(1-t)^{\epsilon-1}\,,
\label{eq:hint}
\end{equation}
where the integral converges for $\mathrm{Re}\,\epsilon<\tfrac12$.

The fifth row of eq.~\eqref{eq:DEx} reads
\begin{equation}
\begin{gathered}
\frac{\partial\Mc_3}{\partial x}=\epsilon\Bigl[\frac{2}{x}-\frac{1}{2(x-1)}-\frac{1}{x-\kappa}\Bigr]\Mc_3+\epsilon\,S\,,\\
\begin{aligned}
S={}&-\frac{2}{x}\bigl(\Mc_1+\Mch_1\bigr)+\frac{\Mc_1}{x-1}\\
&+\frac{\Mch_2'}{4(x-1)}+\frac{2\,\Mch_1}{x-\kappa}\,.
\end{aligned}
\end{gathered}
\label{eq:row5}
\end{equation}
Its homogeneous solution is the $x$-dependent factor given in eq.~\eqref{eq:M3:homsolution},
\begin{equation}
H(x)=x^{2\epsilon}\,(1-x)^{-\epsilon/2}\,(\kappa-x)^{-\epsilon}\,,
\label{eq:Hhom}
\end{equation}
and the general solution becomes
\begin{equation}
\Mc_3=H(x)\,\biggl[\,C(\kappa)+\epsilon\int_0^x dt\,\frac{S(t)}{H(t)}\,\biggr]\,.
\label{eq:gensol}
\end{equation}
The term
$C(\kappa)\,H(x)$ is the term proportional to $x^{2\epsilon}$ that is excluded
by the expansion by regions (sec.~\ref{sec:boundary}). Hence $C(\kappa)=0$ and
\begin{equation}
\Mc_3=\epsilon\,H(x)\int_0^x dt\,\frac{S(t)}{H(t)}\,.
\label{eq:desol}
\end{equation}
The integral converges for $\mathrm{Re}\,\epsilon<0$. For $x\to0$ and
$\mathrm{Re}\,\epsilon>-\tfrac12$, the right-hand side tends to $2b_1$, in
agreement with eq.~\eqref{eq:threshold}.

The inhomogeneous term $S$ consists of three groups of terms. The
corresponding integrals are evaluated in app.~\ref{app:integrals}. The
terms with $\Mch_1$ form an Euler integral and give an Appell function $F_1$ of
the arguments $x$ and $x/\kappa$. The term of $\Mch_2'$ proportional
to $b_2$ gives an incomplete Beta function, which we write in terms of the
function $\xi_\epsilon$ defined below. The remaining terms, with $\Mc_1$
and with the function $h$ of $\Mch_2'$, give the image of the first
contribution to $\Mc_3$ under the exchange~\eqref{eq:swapxk}. The result is
\begin{equation}
\begin{split}
\Mc_3&=(1-x)^{-\epsilon/2}\sum_{k\in\{\kappa,\hat\kappa\}}\Bigl(1-\frac{x}{k}\Bigr)^{-\epsilon}\\
&\quad\times\Bigl[\,b_1\,F_1\Bigl(-2\epsilon;-\epsilon,1;1-2\epsilon;x,\frac{x}{k}\Bigr)\\
&\qquad+\frac{b_2}{4}\,x^{2\epsilon}\,\xi_\epsilon\Bigl(\frac{1}{k}\Bigr)\Bigr]\,,
\end{split}
\label{eq:M3closed}
\end{equation}
where $\hat\kappa=(\kappa-x)/(\kappa-1)$ is the image of $\kappa$ under the
exchange~\eqref{eq:swapxk}. Here $F_1$ is the Appell function,
\begin{equation}
\begin{split}
&F_1\Bigl(-2\epsilon;-\epsilon,1;1-2\epsilon;x,z\Bigr)\\
&\quad=\sum_{m,n=0}^{\infty}\frac{-2\epsilon}{m+n-2\epsilon}\,\frac{(-\epsilon)_m}{m!}\,x^m z^n\\
&\quad=-2\epsilon\int_0^1 dw\,w^{-1-2\epsilon}\,\frac{(1-xw)^{\epsilon}}{1-zw}\,,
\end{split}
\label{eq:F1def}
\end{equation}
with $(a)_m=a(a+1)\cdots(a+m-1)$ and $(a)_0=1$. The series converges for
$|x|<1$ and $|z|<1$ and defines $F_1$ for every $\epsilon$, with poles at
$\epsilon=\tfrac12,1,\tfrac32,\ldots$. The integral representation holds for
$\mathrm{Re}\,\epsilon<0$. The function $\xi_\epsilon$ is
\begin{equation}
\begin{split}
\xi_\epsilon(v)&={}_2F_1(1,-2\epsilon;1-\epsilon;v)\\
&\quad-\frac{\Gamma(1-\epsilon)^2}{\Gamma(1-2\epsilon)}\,\bigl[v(1-v)\bigr]^{\epsilon}\,,
\end{split}
\label{eq:xidef}
\end{equation}
which is an entire function of $\epsilon$ for $0<v<1$, i.e.\ analytic in the
whole complex $\epsilon$ plane: the poles of the two terms at
$\epsilon=1,2,\ldots$ cancel, as the integral
representation~\eqref{eq:xiint} shows.

Eq.~\eqref{eq:M3closed} gives the master integral $\Mc_3$ in closed form in $d$ dimensions in the
entire physical region~\eqref{eq:physregxk}. For $0<x<1$ and $\kappa>1$, the
arguments $x$, $x/\kappa$, $x/\hat\kappa$, $1/\kappa$
and $1/\hat\kappa$ all lie between $0$ and $1$, where
$F_1$ and ${}_2F_1$ are analytic. No analytic continuation is therefore
needed. On the boundaries $\kappa=1$ and $\kappa\to\infty$,
eq.~\eqref{eq:M3closed} is understood as a limit. The limit is finite, because
the singular terms of the two functions $\xi_\epsilon$ cancel in the sum over
$k$. The
exchange~\eqref{eq:swapxk}, $\kappa\leftrightarrow\hat\kappa$, interchanges
the two terms of the sum in eq.~\eqref{eq:M3closed}. The
symmetry~\eqref{eq:symmetry} of $\Mc_3$ under $r\to1/r$ is therefore manifest.
The terms with $b_1$ are analytic at $x=0$, like the contribution of the region
$k\sim Q$, and their terms of order $x$ cancel in the sum over $k$. The terms
with $b_2$ are $x^{2\epsilon}$ times a function analytic at $x=0$, like the
contribution of the potential region, and start at $x^{1+2\epsilon}$. This is
the structure found in sec.~\ref{sec:boundary}, and it gives
eq.~\eqref{eq:M3threshold}.

Eq.~\eqref{eq:desol} and the integrals of parts (a) and (c) in app.~\ref{app:integrals} require $\mathrm{Re}\,\epsilon<0$. Only there do
the integrals converge at their lower limit. The result, however, is not
restricted to this region. The master integral $\Mc_3$, defined in
dimensional regularization, is a meromorphic function of $\epsilon$. With $F_1$
given by its series, so is the right-hand side of eq.~\eqref{eq:M3closed}. The
two coincide for $\mathrm{Re}\,\epsilon<0$, and therefore for every complex
$\epsilon$. The singularities of $\Mc_3$ are poles, which can occur only at
integer and half-integer values of $\epsilon$, i.e.\ at integer values of $d$.
For $x>0$, apart from the double pole at $\epsilon=0$, the pole closest to the
origin is at $\epsilon=\tfrac12$, with a residue that does not vanish. At
$\epsilon=-\tfrac12$ the poles of $b_1$ and $b_2$ cancel in $\Mc_3$. The
expansion of eq.~\eqref{eq:M3closed} around $\epsilon=0$, i.e.\ the series of
eq.~\eqref{eq:allorders}, therefore converges for $|\epsilon|<\tfrac12$ and
diverges for $|\epsilon|>\tfrac12$, in the entire physical region.
Eq.~\eqref{eq:M3closed} itself holds for $|\epsilon|>\tfrac12$ as well.
The other master integrals, eq.~\eqref{eq:M12b}, are analytic for
$0<|\epsilon|<\tfrac12$. The expansion of the current therefore also converges
for $|\epsilon|<\tfrac12$.

%%%%%%%%%%%%%%%%%%%%%%%%%%%%%%%%%%%%%%%%%%%%%%%%%
\section{Results}
\label{sec:results}
%%%%%%%%%%%%%%%%%%%%%%%%%%%%%%%%%%%%%%%%%%%%%%%%%

\subsection{The master integral $\Mc_3$}

Whereas eq.~\eqref{eq:M3closed} determines the master integral $\Mc_3$ in closed form, we provide here its expansion up to terms of $\mathcal{O}(\epsilon^4)$ as required for N$^3$LO calculations.
We write \par
\begin{strip}
\begin{equation}
  \Mc_3 \;=\; \sum_{n=-2}^{\infty} \epsilon^{\,n} \Bigl( R_3^{(n)} + i\pi\, I_3^{(n)} \Bigr)\,,
\end{equation}
with $R_3^{(n)}$ and $I_3^{(n)}$ real functions of $x$ and $\kappa$. Through
$\mathcal{O}(\epsilon^2)$, eq.~\eqref{eq:allorders} gives the real parts
\begin{align}
R_3^{(-2)} &= \frac{1}{2} \,, \nonumber\\[2pt]
R_3^{(-1)} &= 0 \,,\nonumber \\[2pt]
R_3^{(0)} &= - \frac{19 \pi^{2}}{24} - \frac{3}{8}\,\G{1,1}{x} + \frac{1}{4}\,\G{1,\kappa}{x} + \frac{1}{4}\,\G{\kappa,1}{x} - \frac{1}{2}\,\G{\kappa,\kappa}{x} \,, \nonumber\\[2pt]
R_3^{(1)} &= - \frac{7 \zeta_3}{6} + \frac{\pi^{2}}{2}\,\G{1}{x} - \G{0,1,1}{x} + \G{0,1,\kappa}{x} + \G{0,\kappa,1}{x} - 2\,\G{0,\kappa,\kappa}{x} \nonumber\\
  &\quad - \frac{1}{2}\,\G{1,0,1}{x} + \frac{3}{4}\,\G{1,1,1}{x} - \frac{1}{2}\,\G{1,1,\kappa}{x} - \frac{1}{2}\,\G{1,\kappa,1}{x} + \frac{1}{2}\,\G{1,\kappa,\kappa}{x} \nonumber\\
  &\quad + \frac{1}{2}\,\G{\kappa,1,1}{x} - \frac{1}{2}\,\G{\kappa,1,\kappa}{x} - \frac{1}{2}\,\G{\kappa,\kappa,1}{x} + \G{\kappa,\kappa,\kappa}{x} \,, \nonumber\\[2pt]
R_3^{(2)} &= - \frac{47 \pi^{4}}{2880} + \pi^{2}\,\G{0,1}{x} + \pi^{2}\,\G{1,0}{x} - \frac{13 \pi^{2}}{32}\,\G{1,1}{x} \nonumber\\
  &\quad + \frac{5 \pi^{2}}{48}\,\G{1,\kappa}{x} - \frac{43 \pi^{2}}{48}\,\G{\kappa,1}{x} + \frac{19 \pi^{2}}{24}\,\G{\kappa,\kappa}{x} \nonumber\\
  &\quad - 2\,\G{0,0,1,1}{x} + 2\,\G{0,0,1,\kappa}{x} + 2\,\G{0,0,\kappa,1}{x} - 4\,\G{0,0,\kappa,\kappa}{x} - \G{0,1,0,1}{x} \nonumber\\
  &\quad + \frac{3}{2}\,\G{0,1,1,1}{x} - \G{0,1,1,\kappa}{x} - \G{0,1,\kappa,1}{x} + \G{0,1,\kappa,\kappa}{x} + \G{0,\kappa,1,1}{x} \nonumber\\
  &\quad - \G{0,\kappa,1,\kappa}{x} - \G{0,\kappa,\kappa,1}{x} + 2\,\G{0,\kappa,\kappa,\kappa}{x} - \G{1,0,0,1}{x} + \frac{3}{2}\,\G{1,0,1,1}{x} \nonumber\\
  &\quad - \G{1,0,1,\kappa}{x} - \G{1,0,\kappa,1}{x} + \G{1,0,\kappa,\kappa}{x} + \G{1,1,0,1}{x} - \frac{39}{32}\,\G{1,1,1,1}{x} \nonumber\\
  &\quad + \frac{13}{16}\,\G{1,1,1,\kappa}{x} + \frac{13}{16}\,\G{1,1,\kappa,1}{x} - \frac{5}{8}\,\G{1,1,\kappa,\kappa}{x} - \frac{1}{2}\,\G{1,\kappa,0,1}{x} \nonumber\\
  &\quad + \frac{5}{16}\,\G{1,\kappa,1,1}{x} - \frac{1}{8}\,\G{1,\kappa,1,\kappa}{x} - \frac{1}{8}\,\G{1,\kappa,\kappa,1}{x} - \frac{1}{4}\,\G{1,\kappa,\kappa,\kappa}{x} + \G{\kappa,0,1,1}{x} \nonumber\\
  &\quad - \G{\kappa,0,1,\kappa}{x} - \G{\kappa,0,\kappa,1}{x} + 2\,\G{\kappa,0,\kappa,\kappa}{x} + \frac{1}{2}\,\G{\kappa,1,0,1}{x} - \frac{11}{16}\,\G{\kappa,1,1,1}{x} \nonumber\\
  &\quad + \frac{3}{8}\,\G{\kappa,1,1,\kappa}{x} + \frac{3}{8}\,\G{\kappa,1,\kappa,1}{x} - \frac{1}{4}\,\G{\kappa,1,\kappa,\kappa}{x} - \frac{5}{8}\,\G{\kappa,\kappa,1,1}{x} + \frac{3}{4}\,\G{\kappa,\kappa,1,\kappa}{x} \nonumber\\
  &\quad + \frac{3}{4}\,\G{\kappa,\kappa,\kappa,1}{x} - \frac{3}{2}\,\G{\kappa,\kappa,\kappa,\kappa}{x} \,,
\end{align}
and the imaginary parts are
\begin{align}
I_3^{(-2)} &= 0 \,, \nonumber\\[2pt]
I_3^{(-1)} &= 1 \,, \nonumber\\[2pt]
I_3^{(0)} &= - \frac{1}{2}\,\G{1}{x} \,, \nonumber \\[2pt]
I_3^{(1)} &= - \frac{\pi^{2}}{4} - \G{0,1}{x} - \G{1,0}{x} + \frac{1}{4}\,\G{1,1}{x} + \G{\kappa,1}{x} - \G{\kappa,\kappa}{x} \,, \nonumber\\[2pt]
I_3^{(2)} &= - \frac{7 \zeta_3}{3} - \frac{\pi^{2}}{24}\,\G{1}{x} - 2\,\G{0,0,1}{x} - 2\,\G{0,1,0}{x} + \G{0,1,\kappa}{x} \nonumber\\
  &\quad + 3\,\G{0,\kappa,1}{x} - 4\,\G{0,\kappa,\kappa}{x} - 2\,\G{1,0,0}{x} + \G{1,0,1}{x} - \G{1,0,\kappa}{x} + 2\,\G{1,1,0}{x} \nonumber\\
  &\quad - \frac{1}{8}\,\G{1,1,1}{x} - \G{1,\kappa,0}{x} - \frac{1}{2}\,\G{1,\kappa,1}{x} + \frac{1}{2}\,\G{1,\kappa,\kappa}{x} + \G{\kappa,0,1}{x} + \G{\kappa,1,0}{x} \nonumber\\
  &\quad - \frac{1}{2}\,\G{\kappa,1,\kappa}{x} - \frac{3}{2}\,\G{\kappa,\kappa,1}{x} + 2\,\G{\kappa,\kappa,\kappa}{x} \,.
\end{align}
\begin{multicols}{2}
The terms of order $\epsilon^3$ and $\epsilon^4$ are too long to be shown here,
with several hundred GPLs at order $\epsilon^4$. They are given in
the ancillary files. The invariance of $\Mc_3$ under $r\to1/r$,
eq.~\eqref{eq:symmetry}, i.e.\ under the map~\eqref{eq:swapxk}, is not manifest
in this representation, but it holds at every order. It is manifest in the closed form~\eqref{eq:M3closed}, whose expansion in
$\epsilon$ gives the coefficients above.

\subsection{The one-loop current}

In terms of the pure functions of sec.~\ref{sec:diffeq}, eq.~\eqref{eq:GinMcal}
can be written as
\begin{equation}
\begin{split}
&\sum_{n=-2}^{\infty}\epsilon^n\Bigl(R^{(n)}_{ij}+i\pi\, I^{(n)}_{ij}\Bigr)
=2\,\Mc_3+\frac{1}{2\beta}\,\Mch_2'\\
&\qquad+\rho_1\bigl(\Mc_1+\Mch_1-\Mc_3\bigr)+\rho_2\bigl(\Mc_2'-\Mch_2'\bigr)\,.
\end{split}
\label{eq:Gpure}
\end{equation}
Here we used that in eq.~\eqref{eq:GinMcal} the coefficients of $\Mc_1$ and
$\Mc_3$ add up to $2$, and those of $\Mc_2'$ and $\Mch_2'$ to $1/(2\beta)$,
with $\beta$ the relative velocity of the heavy quarks. The three
rational functions are
\begin{equation}
\begin{gathered}
\frac{1}{\beta}=\frac{1+y^2}{1-y^2}=\frac{2-x}{x}\,,\\
\rho_1=\frac{r\,(1+y^2)}{(r-y)(1-ry)}=\frac{\kappa(\kappa-x)(2-x)}{(\kappa-1)\,x^2}\,,
\end{gathered}
\label{eq:rhos}
\end{equation}
\begin{equation}
\begin{split}
\rho_2&=\frac{(1+y^2)(r-2y+ry^2)}{4(1-y^2)(r-y)(1-ry)}\\
&=\frac{\kappa(2-x)(\kappa+x-2)}{4(\kappa-1)\,x^2}\,.
\end{split}
\label{eq:rho2}
\end{equation}
The integrals $\Mc_3$ and $\Mch_2'$ and the combinations that multiply $\rho_1$
and $\rho_2$ in eq.~\eqref{eq:Gpure} are pure (sec.~\ref{sec:Goncharov}). With the closed
forms~\eqref{eq:M12b} and~\eqref{eq:M3closed}, eq.~\eqref{eq:Gpure} gives the
one-loop current for two massive emitters in closed form in $d$ dimensions. Through
$\mathcal{O}(\epsilon)$, the order to which the current was
known~\cite{Bierenbaum:2011gg,Czakon:2018iev}, the coefficients read
\end{multicols}
\begin{align}
R_{ij}^{(-2)} &= 1 \,, \nonumber\\*[6pt]
R_{ij}^{(-1)} &= - \tfrac{1}{2}\beta^{-1}\,\G{1}{x} \,, \nonumber\\[6pt]
R_{ij}^{(0)} &= \pi^{2}\bigl(-\tfrac{19}{12}+\beta^{-1}\bigr) - \beta^{-1}\,\G{0,1}{x} + \bigl(-\tfrac{3}{4}+\beta^{-1}+\tfrac{1}{2}\rho_1-2\rho_2\bigr)\,\G{1,1}{x} \nonumber\\
  &\quad + \bigl(\tfrac{1}{2}-\tfrac{1}{2}\beta^{-1}-\tfrac{1}{2}\rho_1+2\rho_2\bigr)\,\G{1,\kappa}{x} + \bigl(\tfrac{1}{2}-\tfrac{1}{2}\beta^{-1}-\tfrac{1}{2}\rho_1+2\rho_2\bigr)\,\G{\kappa,1}{x} \nonumber\\
  &\quad + \bigl(-1+\rho_1\bigr)\,\G{\kappa,\kappa}{x} \,, \nonumber\\[6pt]
R_{ij}^{(1)} &= - \tfrac{7}{3}\zeta_3 + 2\pi^{2}\beta^{-1}\,\G{0}{x} + \pi^{2}\bigl(1-\tfrac{17}{24}\beta^{-1}-\tfrac{1}{2}\rho_1+2\rho_2\bigr)\,\G{1}{x} + \pi^{2}\bigl(\beta^{-1}-4\rho_2\bigr)\,\G{\kappa}{x} \nonumber\\
  &\quad - 2\beta^{-1}\,\G{0,0,1}{x} + \bigl(-2+2\beta^{-1}+\rho_1-4\rho_2\bigr)\,\G{0,1,1}{x} \nonumber\\
  &\quad + \bigl(2-\beta^{-1}-\rho_1+4\rho_2\bigr)\,\G{0,1,\kappa}{x} + \bigl(2-\beta^{-1}-\rho_1+4\rho_2\bigr)\,\G{0,\kappa,1}{x} \nonumber\\
  &\quad + \bigl(-4+2\rho_1\bigr)\,\G{0,\kappa,\kappa}{x} + \bigl(-1+\tfrac{3}{2}\beta^{-1}+\tfrac{1}{2}\rho_1-2\rho_2\bigr)\,\G{1,0,1}{x} \nonumber\\
  &\quad + \bigl(\tfrac{3}{2}-\tfrac{13}{8}\beta^{-1}-\tfrac{3}{4}\rho_1+3\rho_2\bigr)\,\G{1,1,1}{x} + \bigl(-1+\beta^{-1}+\tfrac{1}{2}\rho_1-2\rho_2\bigr)\,\G{1,1,\kappa}{x} \nonumber\\
  &\quad + \bigl(-1+\beta^{-1}+\tfrac{1}{2}\rho_1-2\rho_2\bigr)\,\G{1,\kappa,1}{x} + \bigl(1-\tfrac{1}{2}\beta^{-1}-\tfrac{1}{2}\rho_1\bigr)\,\G{1,\kappa,\kappa}{x} \nonumber\\
  &\quad + \bigl(-\beta^{-1}+4\rho_2\bigr)\,\G{\kappa,0,1}{x} + \bigl(1+\beta^{-1}-\tfrac{1}{2}\rho_1-2\rho_2\bigr)\,\G{\kappa,1,1}{x} \nonumber\\
  &\quad + \bigl(-1-\tfrac{1}{2}\beta^{-1}+\tfrac{1}{2}\rho_1\bigr)\,\G{\kappa,1,\kappa}{x} + \bigl(-1-\tfrac{1}{2}\beta^{-1}+\tfrac{1}{2}\rho_1\bigr)\,\G{\kappa,\kappa,1}{x} \nonumber\\
  &\quad + \bigl(2-\rho_1\bigr)\,\G{\kappa,\kappa,\kappa}{x}
\end{align}
for the real part and
\begin{align}
I_{ij}^{(-2)} &= 0 \,, \nonumber\\[6pt]
I_{ij}^{(-1)} &= 2-\beta^{-1} \,, \nonumber\\[6pt]
I_{ij}^{(0)} &= - 2\beta^{-1}\,\G{0}{x} + \bigl(-1+\tfrac{1}{2}\beta^{-1}+\tfrac{1}{2}\rho_1-2\rho_2\bigr)\,\G{1}{x} + \bigl(-\beta^{-1}+4\rho_2\bigr)\,\G{\kappa}{x} \,, \nonumber\\[6pt]
I_{ij}^{(1)} &= - \pi^{2}\bigl(\tfrac{1}{2}+\tfrac{1}{12}\beta^{-1}\bigr) - 4\beta^{-1}\,\G{0,0}{x} + \bigl(-2+\beta^{-1}+\rho_1-4\rho_2\bigr)\,\G{0,1}{x} \nonumber\\
  &\quad + \bigl(-2\beta^{-1}+8\rho_2\bigr)\,\G{0,\kappa}{x} + \bigl(-2+3\beta^{-1}+\rho_1-4\rho_2\bigr)\,\G{1,0}{x} + \bigl(\tfrac{1}{2}-\tfrac{1}{4}\beta^{-1}\bigr)\,\G{1,1}{x} \nonumber\\
  &\quad + \bigl(\tfrac{1}{2}\beta^{-1}-\tfrac{1}{2}\rho_1\bigr)\,\G{1,\kappa}{x} + \bigl(-2\beta^{-1}+8\rho_2\bigr)\,\G{\kappa,0}{x} + \bigl(2+\tfrac{1}{2}\beta^{-1}-\tfrac{3}{2}\rho_1\bigr)\,\G{\kappa,1}{x} \nonumber\\
  &\quad + \bigl(-2-\beta^{-1}+2\rho_1\bigr)\,\G{\kappa,\kappa}{x}
\end{align}
\begin{multicols}{2}\setlength{\parindent}{1.5em}
\noindent for the imaginary part. The imaginary part at $\mathcal{O}(1/\epsilon)$,
$I^{(-1)}_{ij}=2-1/\beta$, exhibits the Coulomb singularity at threshold. At
this order, $-1/\beta$ comes only from $\Mch_2'/(2\beta)$ in
eq.~\eqref{eq:Gpure}, and the constant $2$ from $2\Mc_3$. The combinations $\Mc_1+\Mch_1-\Mc_3$ and
$\Mc_2'-\Mch_2'$, which multiply $\rho_1$ and $\rho_2$ in
eq.~\eqref{eq:Gpure}, vanish at threshold. The first vanishes because $\Mc_1$
and $\Mch_1$ tend to $b_1$ and $\Mc_3$ to $2b_1$ (eq.~\eqref{eq:bvec}). The
second vanishes because $\Mc_2'$ and $\Mch_2'$ differ only by
$r^{-\epsilon}\to r^{\epsilon}$, and $r\to1$. Both vanish only linearly in
$x$, up to powers of $\log x$, while $\rho_1,\rho_2\propto1/x^2$. At higher
orders in $\epsilon$ they therefore also contribute terms proportional to
$1/x$. In $I^{(0)}_{ij}$, for example, the terms with $\rho_1$ and $\rho_2$
behave as $-\kappa^2/[(\kappa-1)x]$ and $(\kappa-2)^2/[(\kappa-1)x]$ near
threshold. The dependence on $\kappa$ cancels in their sum, $-4/x$. At every
order, the leading behavior of the sum of these two terms follows from $2\epsilon\,b_2\,x^{-1+2\epsilon}$, that of $\Mch_2'/(2\beta)$ from $b_2\,x^{-1+2\epsilon}$, and that of the full current from $(1+2 \epsilon)\, b_2\, x^{-1+2 \epsilon}$, with $b_2$ of eq.~\eqref{eq:bvec}.

The coefficients of order $\epsilon^2$, $\epsilon^3$ and $\epsilon^4$ are new.
Those of order $\epsilon^2$ read
\end{multicols}
\begin{align}
R_{ij}^{(2)} &= \pi^{4}\bigl(-\tfrac{47}{1440}+\tfrac{5}{12}\beta^{-1}\bigr) + \tfrac{7}{6}\zeta_3\beta^{-1}\,\G{1}{x} + 4\pi^{2}\beta^{-1}\,\G{0,0}{x} \nonumber\\
  &\quad + \pi^{2}\bigl(2-\tfrac{17}{12}\beta^{-1}-\rho_1+4\rho_2\bigr)\,\G{0,1}{x} + \pi^{2}\bigl(2\beta^{-1}-8\rho_2\bigr)\,\G{0,\kappa}{x} \nonumber\\
  &\quad + \pi^{2}\bigl(2-3\beta^{-1}-\rho_1+4\rho_2\bigr)\,\G{1,0}{x} \nonumber\\
  &\quad + \pi^{2}\bigl(-\tfrac{13}{16}+\tfrac{2}{3}\beta^{-1}+\tfrac{5}{24}\rho_1-\tfrac{5}{6}\rho_2\bigr)\,\G{1,1}{x} \nonumber\\
  &\quad + \pi^{2}\bigl(\tfrac{5}{24}-\tfrac{17}{24}\beta^{-1}+\tfrac{7}{24}\rho_1+\tfrac{5}{6}\rho_2\bigr)\,\G{1,\kappa}{x} \nonumber\\
  &\quad + \pi^{2}\bigl(2\beta^{-1}-8\rho_2\bigr)\,\G{\kappa,0}{x} \nonumber\\
  &\quad + \pi^{2}\bigl(-\tfrac{43}{24}-\tfrac{17}{24}\beta^{-1}+\tfrac{31}{24}\rho_1+\tfrac{5}{6}\rho_2\bigr)\,\G{\kappa,1}{x} \nonumber\\
  &\quad + \pi^{2}\bigl(\tfrac{19}{12}+\beta^{-1}-\tfrac{19}{12}\rho_1\bigr)\,\G{\kappa,\kappa}{x} - 4\beta^{-1}\,\G{0,0,0,1}{x} \nonumber\\
  &\quad + \bigl(-4+4\beta^{-1}+2\rho_1-8\rho_2\bigr)\,\G{0,0,1,1}{x} + \bigl(4-2\beta^{-1}-2\rho_1+8\rho_2\bigr)\,\G{0,0,1,\kappa}{x} \nonumber\\
  &\quad + \bigl(4-2\beta^{-1}-2\rho_1+8\rho_2\bigr)\,\G{0,0,\kappa,1}{x} + \bigl(-8+4\rho_1\bigr)\,\G{0,0,\kappa,\kappa}{x} \nonumber\\
  &\quad + \bigl(-2+3\beta^{-1}+\rho_1-4\rho_2\bigr)\,\G{0,1,0,1}{x} + \bigl(3-\tfrac{13}{4}\beta^{-1}-\tfrac{3}{2}\rho_1+6\rho_2\bigr)\,\G{0,1,1,1}{x} \nonumber\\
  &\quad + \bigl(-2+2\beta^{-1}+\rho_1-4\rho_2\bigr)\,\G{0,1,1,\kappa}{x} + \bigl(-2+2\beta^{-1}+\rho_1-4\rho_2\bigr)\,\G{0,1,\kappa,1}{x} \nonumber\\
  &\quad + \bigl(2-\beta^{-1}-\rho_1\bigr)\,\G{0,1,\kappa,\kappa}{x} + \bigl(-2\beta^{-1}+8\rho_2\bigr)\,\G{0,\kappa,0,1}{x} \nonumber\\
  &\quad + \bigl(2+2\beta^{-1}-\rho_1-4\rho_2\bigr)\,\G{0,\kappa,1,1}{x} + \bigl(-2-\beta^{-1}+\rho_1\bigr)\,\G{0,\kappa,1,\kappa}{x} \nonumber\\
  &\quad + \bigl(-2-\beta^{-1}+\rho_1\bigr)\,\G{0,\kappa,\kappa,1}{x} + \bigl(4-2\rho_1\bigr)\,\G{0,\kappa,\kappa,\kappa}{x} \nonumber\\
  &\quad + \bigl(-2+3\beta^{-1}+\rho_1-4\rho_2\bigr)\,\G{1,0,0,1}{x} + \bigl(3-3\beta^{-1}-\tfrac{3}{2}\rho_1+6\rho_2\bigr)\,\G{1,0,1,1}{x} \nonumber\\
  &\quad + \bigl(-2+\tfrac{3}{2}\beta^{-1}+\rho_1-4\rho_2\bigr)\,\G{1,0,1,\kappa}{x} \nonumber\\
  &\quad + \bigl(-2+\tfrac{3}{2}\beta^{-1}+\rho_1-4\rho_2\bigr)\,\G{1,0,\kappa,1}{x} + \bigl(2-\rho_1\bigr)\,\G{1,0,\kappa,\kappa}{x} \nonumber\\
  &\quad + \bigl(2-\tfrac{9}{4}\beta^{-1}-\rho_1+4\rho_2\bigr)\,\G{1,1,0,1}{x} \nonumber\\
  &\quad + \bigl(-\tfrac{39}{16}+\tfrac{5}{2}\beta^{-1}+\tfrac{5}{4}\rho_1-5\rho_2\bigr)\,\G{1,1,1,1}{x} \nonumber\\
  &\quad + \bigl(\tfrac{13}{8}-\tfrac{13}{8}\beta^{-1}-\tfrac{7}{8}\rho_1+\tfrac{7}{2}\rho_2\bigr)\,\G{1,1,1,\kappa}{x} \nonumber\\
  &\quad + \bigl(\tfrac{13}{8}-\tfrac{13}{8}\beta^{-1}-\tfrac{7}{8}\rho_1+\tfrac{7}{2}\rho_2\bigr)\,\G{1,1,\kappa,1}{x} \nonumber\\
  &\quad + \bigl(-\tfrac{5}{4}+\beta^{-1}+\tfrac{3}{4}\rho_1-2\rho_2\bigr)\,\G{1,1,\kappa,\kappa}{x} \nonumber\\
  &\quad + \bigl(-1+\tfrac{3}{2}\beta^{-1}+\tfrac{1}{2}\rho_1-4\rho_2\bigr)\,\G{1,\kappa,0,1}{x} \nonumber\\
  &\quad + \bigl(\tfrac{5}{8}-\tfrac{13}{8}\beta^{-1}-\tfrac{3}{8}\rho_1+\tfrac{7}{2}\rho_2\bigr)\,\G{1,\kappa,1,1}{x} \nonumber\\
  &\quad + \bigl(-\tfrac{1}{4}+\beta^{-1}+\tfrac{1}{4}\rho_1-2\rho_2\bigr)\,\G{1,\kappa,1,\kappa}{x} \nonumber\\
  &\quad + \bigl(-\tfrac{1}{4}+\beta^{-1}+\tfrac{1}{4}\rho_1-2\rho_2\bigr)\,\G{1,\kappa,\kappa,1}{x} \nonumber\\
  &\quad + \bigl(-\tfrac{1}{2}-\tfrac{1}{2}\beta^{-1}+2\rho_2\bigr)\,\G{1,\kappa,\kappa,\kappa}{x} + \bigl(-2\beta^{-1}+8\rho_2\bigr)\,\G{\kappa,0,0,1}{x} \nonumber\\
  &\quad + \bigl(2+2\beta^{-1}-\rho_1-4\rho_2\bigr)\,\G{\kappa,0,1,1}{x} + \bigl(-2-\beta^{-1}+\rho_1\bigr)\,\G{\kappa,0,1,\kappa}{x} \nonumber\\
  &\quad + \bigl(-2-\beta^{-1}+\rho_1\bigr)\,\G{\kappa,0,\kappa,1}{x} + \bigl(4-2\rho_1\bigr)\,\G{\kappa,0,\kappa,\kappa}{x} \nonumber\\
  &\quad + \bigl(1+\tfrac{3}{2}\beta^{-1}-\tfrac{1}{2}\rho_1-4\rho_2\bigr)\,\G{\kappa,1,0,1}{x} \nonumber\\
  &\quad + \bigl(-\tfrac{11}{8}-\tfrac{13}{8}\beta^{-1}+\tfrac{5}{8}\rho_1+\tfrac{7}{2}\rho_2\bigr)\,\G{\kappa,1,1,1}{x} \nonumber\\
  &\quad + \bigl(\tfrac{3}{4}+\beta^{-1}-\tfrac{1}{4}\rho_1-2\rho_2\bigr)\,\G{\kappa,1,1,\kappa}{x} \nonumber\\
  &\quad + \bigl(\tfrac{3}{4}+\beta^{-1}-\tfrac{1}{4}\rho_1-2\rho_2\bigr)\,\G{\kappa,1,\kappa,1}{x} \nonumber\\
  &\quad + \bigl(-\tfrac{1}{2}-\tfrac{1}{2}\beta^{-1}+2\rho_2\bigr)\,\G{\kappa,1,\kappa,\kappa}{x} - \beta^{-1}\,\G{\kappa,\kappa,0,1}{x} \nonumber\\
  &\quad + \bigl(-\tfrac{5}{4}+\beta^{-1}+\tfrac{3}{4}\rho_1-2\rho_2\bigr)\,\G{\kappa,\kappa,1,1}{x} \nonumber\\
  &\quad + \bigl(\tfrac{3}{2}-\tfrac{1}{2}\beta^{-1}-\rho_1+2\rho_2\bigr)\,\G{\kappa,\kappa,1,\kappa}{x} \nonumber\\
  &\quad + \bigl(\tfrac{3}{2}-\tfrac{1}{2}\beta^{-1}-\rho_1+2\rho_2\bigr)\,\G{\kappa,\kappa,\kappa,1}{x} \nonumber\\
  &\quad + \bigl(-3+2\rho_1\bigr)\,\G{\kappa,\kappa,\kappa,\kappa}{x}
\end{align}
for the real part and
\begin{align}
I_{ij}^{(2)} &= \zeta_3\bigl(-\tfrac{14}{3}+\tfrac{1}{3}\beta^{-1}\bigr) - \tfrac{1}{6}\pi^{2}\beta^{-1}\,\G{0}{x} \nonumber\\
  &\quad + \pi^{2}\bigl(-\tfrac{1}{12}+\tfrac{3}{8}\beta^{-1}+\tfrac{1}{24}\rho_1-\tfrac{1}{6}\rho_2\bigr)\,\G{1}{x} \nonumber\\
  &\quad + \pi^{2}\bigl(-\tfrac{1}{12}\beta^{-1}+\tfrac{1}{3}\rho_2\bigr)\,\G{\kappa}{x} - 8\beta^{-1}\,\G{0,0,0}{x} \nonumber\\
  &\quad + \bigl(-4+2\beta^{-1}+2\rho_1-8\rho_2\bigr)\,\G{0,0,1}{x} + \bigl(-4\beta^{-1}+16\rho_2\bigr)\,\G{0,0,\kappa}{x} \nonumber\\
  &\quad + \bigl(-4+6\beta^{-1}+2\rho_1-8\rho_2\bigr)\,\G{0,1,0}{x} - \tfrac{1}{2}\beta^{-1}\,\G{0,1,1}{x} \nonumber\\
  &\quad + \bigl(2+\beta^{-1}-\rho_1\bigr)\,\G{0,1,\kappa}{x} + \bigl(-4\beta^{-1}+16\rho_2\bigr)\,\G{0,\kappa,0}{x} \nonumber\\
  &\quad + \bigl(6+\beta^{-1}-3\rho_1\bigr)\,\G{0,\kappa,1}{x} + \bigl(-8-2\beta^{-1}+4\rho_1\bigr)\,\G{0,\kappa,\kappa}{x} \nonumber\\
  &\quad + \bigl(-4+6\beta^{-1}+2\rho_1-8\rho_2\bigr)\,\G{1,0,0}{x} + \bigl(2-\tfrac{3}{2}\beta^{-1}-\rho_1+4\rho_2\bigr)\,\G{1,0,1}{x} \nonumber\\
  &\quad + \bigl(-2+3\beta^{-1}+\rho_1-8\rho_2\bigr)\,\G{1,0,\kappa}{x} + \bigl(4-\tfrac{9}{2}\beta^{-1}-2\rho_1+8\rho_2\bigr)\,\G{1,1,0}{x} \nonumber\\
  &\quad + \bigl(-\tfrac{1}{4}+\tfrac{1}{8}\beta^{-1}+\tfrac{1}{8}\rho_1-\tfrac{1}{2}\rho_2\bigr)\,\G{1,1,1}{x} \nonumber\\
  &\quad + \bigl(-\tfrac{1}{4}\beta^{-1}+\rho_2\bigr)\,\G{1,1,\kappa}{x} + \bigl(-2+3\beta^{-1}+\rho_1-8\rho_2\bigr)\,\G{1,\kappa,0}{x} \nonumber\\
  &\quad + \bigl(-1-\tfrac{1}{4}\beta^{-1}+\tfrac{1}{2}\rho_1+\rho_2\bigr)\,\G{1,\kappa,1}{x} \nonumber\\
  &\quad + \bigl(1+\tfrac{1}{2}\beta^{-1}-\tfrac{1}{2}\rho_1-2\rho_2\bigr)\,\G{1,\kappa,\kappa}{x} + \bigl(-4\beta^{-1}+16\rho_2\bigr)\,\G{\kappa,0,0}{x} \nonumber\\
  &\quad + \bigl(2+\beta^{-1}-\rho_1\bigr)\,\G{\kappa,0,1}{x} - 2\beta^{-1}\,\G{\kappa,0,\kappa}{x} \nonumber\\
  &\quad + \bigl(2+3\beta^{-1}-\rho_1-8\rho_2\bigr)\,\G{\kappa,1,0}{x} + \bigl(-\tfrac{1}{4}\beta^{-1}+\rho_2\bigr)\,\G{\kappa,1,1}{x} \nonumber\\
  &\quad + \bigl(-1+\tfrac{1}{2}\beta^{-1}+\tfrac{1}{2}\rho_1-2\rho_2\bigr)\,\G{\kappa,1,\kappa}{x} - 2\beta^{-1}\,\G{\kappa,\kappa,0}{x} \nonumber\\
  &\quad + \bigl(-3+\tfrac{1}{2}\beta^{-1}+\tfrac{3}{2}\rho_1-2\rho_2\bigr)\,\G{\kappa,\kappa,1}{x} \nonumber\\
  &\quad + \bigl(4-\beta^{-1}-2\rho_1+4\rho_2\bigr)\,\G{\kappa,\kappa,\kappa}{x}
\end{align}
\end{strip}
\noindent for the imaginary part. The coefficients of order $\epsilon^3$ and
$\epsilon^4$ are again too long to be shown here and are given in the
ancillary files.

\paragraph{Numerical benchmarks}
As a reference for numerical evaluations of the master integral $\Mc_3$ and
of the one-loop current, tab.~\ref{tab:bench} gives their coefficients at the
phase-space point $y=1/4$, $r=3/2$, i.e.\ $v_i\cdot v_j=17/8$, or $x=15/16$,
$\kappa=3/2$.
\begin{table*}[t]
\centering\small
\caption{Coefficients of $\Mc_3$ and of the current, eq.~\eqref{eq:gRI}, at
$y=1/4$, $r=3/2$, i.e.\ $x=15/16$, $\kappa=3/2$. Both are invariant under
$r\to1/r$, so the same values hold at $r=2/3$, i.e.\ $\kappa=9/8$. All digits
shown are significant.\label{tab:bench}}
\begin{tabular}{rrrrr}
\toprule
$n$ & $R_3^{(n)}$ & $I_3^{(n)}$ & $R_{ij}^{(n)}$ & $I_{ij}^{(n)}$ \\
\midrule
$-2$ & $1/2$ & $0$ & $1$ & $0$ \\
$-1$ & $0$ & $1$ & $1.57113360926921$ & $13/15$ \\
$0$ & $-8.81544333383877$ & $1.38629436111989$ & $-0.804669647791226$ & $0.274646389142734$ \\
$1$ & $-18.3583662205923$ & $-1.17756103824487$ & $8.70843308180265$ & $-2.29258987895514$ \\
$2$ & $-26.3263475031261$ & $-4.24669048114495$ & $34.1023639162691$ & $-2.9885360365044$ \\
$3$ & $-39.8502627847833$ & $-6.45991693974032$ & $77.265707732829$ & $-1.53118250948283$ \\
$4$ & $-75.3286495877254$ & $-7.17941790652424$ & $152.382675016217$ & $0.394184696322169$ \\
\bottomrule
\end{tabular}
\end{table*}

\subsection{Ancillary files}
\label{sec:ancillary}

{\urlstyle{tt}
We provide the results through $\mathcal{O}(\epsilon^4)$ as ancillary files in
\texttt{Mathematica} format, in two equivalent representations. Each comes with
a notebook that loads the files, displays them and evaluates them numerically.
A \nolinkurl{README.txt} describes the files. GPLs are written in the notation
of \texttt{PolyLogTools}~\cite{Duhr:2019tlz}. For a master integral
$X\in\{\Mc_1,\Mch_1,\Mc_2,\Mch_2,\Mc_3\}$ in the
normalization~\eqref{eq:Mcal}, we write
\begin{equation}
X=\sum_{n=-2}^{4}\epsilon^n\Bigl(X_R^{(n)}+i\pi X_I^{(n)}\Bigr)+\mathcal{O}(\epsilon^5)\,,
\label{eq:ancillary}
\end{equation}
with real coefficients $X_R^{(n)}$ and $X_I^{(n)}$. For $\Mc_3$ these are
$R_3^{(n)}$ and $I_3^{(n)}$. The files \nolinkurl{master_integrals_x_kappa.m}
and \nolinkurl{soft_current_x_kappa.m} contain the results of this paper in
the variables $x$ and $\kappa$, written \texttt{x} and \texttt{kap}. They
define \nolinkurl{masterIntegralsXK[X]["R"|"I"][n]}, with \texttt{X} $=$
\texttt{"M1"}, \texttt{"M1hat"}, \texttt{"M2"}, \texttt{"M2hat"},
\texttt{"M3"}, and \nolinkurl{softCurrentXK["R"|"I"][n]}, the coefficients
$R^{(n)}_{ij}$ and $I^{(n)}_{ij}$ of eq.~\eqref{eq:gRI}, for $n=-2,\dots,4$.

The files \nolinkurl{master_integrals.m} and \nolinkurl{soft_current.m}
contain the same quantities in the variables $y$ and $r$ of the second
calculation described in sec.~\ref{sec:checks} below. They define
\nolinkurl{masterIntegrals[X]["R"|"I"][n]} and
\nolinkurl{softCurrent["R"|"I"][n]}, in terms of shuffle-reduced GPLs of
argument $y$ with letters $\{0,\pm1,r,1/r\}$ and powers of $\log r$, written as $G(0,\ldots,0;r)$. The
symbols in the two sets of files are distinct, so both can be loaded at the
same time. In all files, as in eq.~\eqref{eq:ancillary}, the imaginary
coefficients do not include the factor $\pi$. Loading the files requires
\texttt{PolyLogTools} and \texttt{HPL}~\cite{Maitre:2005uu,Maitre:2007kp}.
The notebooks \nolinkurl{OneLoopSoftCurrent_x_kappa.nb} and
\nolinkurl{OneLoopSoftCurrent_y_r.nb} evaluate all coefficients at a given
point with \texttt{GiNaC}~\cite{Bauer:2000cp,Vollinga:2004sn}.

The numerical evaluation of GPLs takes longer when the argument approaches one
of the letters. The GPLs of argument $x$ are integrals along the path $[0,x]$.
Their endpoint $x$ is at a distance $1-x$ from the letter ``$1$'', and
$\kappa-x\ge1-x$ from the letter $\kappa$. These distances are small only at
high energies. The representation in $x$ and $\kappa$ is therefore better
suited to the neighborhood of the boundaries $r=y$ and $r=1/y$, where the
letters $r$ and $1/r$ of the representation in $y$ and $r$ approach its
argument $y$. The representation in $y$ and $r$ is better suited to the
high-energy region, where $x$ approaches the letter ``$1$''.}

%%%%%%%%%%%%%%%%%%%%%%%%%%%%%%%%%%%%%%%%%%%%%%%%%
\section{Checks}
\label{sec:checks}
%%%%%%%%%%%%%%%%%%%%%%%%%%%%%%%%%%%%%%%%%%%%%%%%%

We performed the following checks of our results.
\begin{itemize}
\item The expansions of the five master integrals satisfy the differential
equations~\eqref{eq:alphabet} in $x$ and in $\kappa$ exactly, at every order
through $\mathcal{O}(\epsilon^4)$, in both the real and the imaginary part.
We verified this analytically. The GPLs were differentiated symbolically, and
the residuals of the equations were written, order by order in $\epsilon$, as
combinations of GPLs of argument $x$ with coefficients rational in $x$ and
$\kappa$. Since distinct GPLs are linearly independent over rational
functions, a residual vanishes if and only if all its coefficients do. They
all vanish identically.
\item The expansions of $\Mc_1$, $\Mch_1$, $\Mc_2$ and $\Mch_2$ obtained from
the differential equations coincide term by term with those obtained directly
from the closed forms~\eqref{eq:M1closed} and~\eqref{eq:M2closed},
expanded in $\epsilon$ in GPLs of argument $x$, at every order through
$\mathcal{O}(\epsilon^4)$.
\item The results were also obtained in the variables $y$ and $r$. There we
integrated the differential equation in $y$ at fixed $r$, starting from the
high-energy limit $y=0$, determined the remaining function of $r$ from the
equation in $r$, and fixed the constants from the limit $y\to1$, $r\to1$ with
shuffle-regularized expansions. The two representations agree numerically to about $10^{-34}$ at
every order, for the five master integrals and for the current, at four
phase-space points. The constants enter the two calculations in different
ways. Both calculations, however, use the closed forms,
eq.~\eqref{eq:threshold} and the finite limit of $\Mc_3$ at threshold. Their
agreement tests the two constructions of the solution. The common input is
tested by the comparison with \texttt{AMFlow}.
\item Under $r\to1/r$, i.e.\ under the map~\eqref{eq:swapxk}, $\Mc_3$ is
invariant, while $\Mc_1$ and $\Mc_2$ become $\Mch_1$ and $\Mch_2$,
see eq.~\eqref{eq:symmetry}. These relations are not manifest in the GPL
representation. They hold numerically at every order.
\item All five master integrals were compared with a numerical evaluation with
\texttt{AMFlow}~\cite{Liu:2022chg} at $99$ distinct phase-space points, through
$\mathcal{O}(\epsilon^4)$ in both the real and the imaginary part. The points
lie on three lines of fixed $y$, $y\simeq0.942$, $0.36$ and $0.01$ (i.e.\
$x\simeq0.113$, $0.870$ and $0.9999$), from close to threshold to high
velocities. Together they cover emission angles $\theta$ from $2^\circ$ to
$163^\circ$. For this comparison the master
integrals were evaluated in the variables $y$ and $r$, as described above. At
all points and orders the relative deviations are below $10^{-25}$. The
largest occur for $\Mc_1$. For $\Mc_3$ they are below $5\times10^{-30}$.
These deviations reflect the precision of the \texttt{AMFlow} values, which
differs from integral to integral. Since the boundary values at threshold enter at every
point, this comparison also tests them, including the absence of a term
proportional to $x^{2\epsilon}$ in $\Mc_3$. The current assembled from the
\texttt{AMFlow} values of the master integrals agrees with our current at all
these points to better than $10^{-24}$.
For $\Mc_3$ the representation in $x$ and $\kappa$, eq.~\eqref{eq:allorders},
was also compared with \texttt{AMFlow} away from these three lines, at $500$
points spread over the physical region. They cover $x$ from
$3.9\times10^{-4}$ to $0.9999$ and $\theta$ from $1.1^\circ$ to $165^\circ$.
The relative deviations are below $2\times10^{-34}$ through
$\mathcal{O}(\epsilon^2)$, and below $10^{-31}$ and $4\times10^{-28}$ at
$\mathcal{O}(\epsilon^3)$ and $\mathcal{O}(\epsilon^4)$, where they reflect
the precision of the \texttt{AMFlow} values. At six further points, with more
precise \texttt{AMFlow} values, they are below $10^{-35}$ at every order
through $\mathcal{O}(\epsilon^4)$.
\item The current assembled from our master integrals reproduces numerically the results
of~\cite{Bierenbaum:2011gg}, taken from their ancillary file and converted with
eq.~\eqref{eq:toBCM} and the global factor $-1/2$, at every published order,
$\mathcal{O}(\epsilon^{-2})$ through $\mathcal{O}(\epsilon)$, in both the real
and the imaginary part.
\item The closed form~\eqref{eq:M3closed} for the master integral $\Mc_3$ was checked in three ways. First, it satisfies the differential equations in $x$ and in $\kappa$
identically in $\epsilon$, $x$ and $\kappa$. We verified this symbolically, with
the derivatives of $F_1$, $h$ and $\xi_\epsilon$ obtained from their integral
representations, and numerically at fixed complex values of $\epsilon$. The
equation in $\kappa$ was not used to derive eq.~\eqref{eq:M3closed}, so it
provides an independent check.
Second, the closed form agrees with \texttt{AMFlow} evaluated at fixed $\epsilon=0.1$,
$0.3$, $0.45$ and $0.6$ at the two phase-space points
$(x,\kappa)=(0.51,\,51/23)$ and $(0.91,\,9.1)$, to better than $10^{-33}$, and
at $\epsilon=0.2$ at
$(x,\kappa)=(0.42,\,11)$ and $(0.9988,\,1904)$, to better than $10^{-35}$.
The value $\epsilon=0.6$ lies beyond the radius of convergence of the series
in $\epsilon$, so that this point tests the closed form where the expansion
cannot. The point $\kappa=1904$, with $\theta\approx177^\circ$, lies beyond
the angles of the other comparisons. Third, the expansion of the closed form in
$\epsilon$, obtained numerically with Cauchy's integral formula,
agrees with the coefficients of eq.~\eqref{eq:allorders} through
$\mathcal{O}(\epsilon^4)$ at four phase-space points, and through
$\mathcal{O}(\epsilon^6)$ at two, to better than $10^{-34}$. Through $\mathcal{O}(\epsilon^4)$ it also agrees with \texttt{AMFlow} at the
$99$ phase-space points of the comparison above, to better than $10^{-29}$, as
does the GPL representation of $\Mc_3$. At all the phase-space points of the \texttt{AMFlow} comparisons above, the
closed form and the GPL representation of $\Mc_3$ agree with each other to
better than $10^{-34}$.
\end{itemize}

%%%%%%%%%%%%%%%%%%%%%%%%%%%%%%%%%%%%%%%%%%%%%%%%%
\section{Conclusions}
\label{sec:conclusions}
%%%%%%%%%%%%%%%%%%%%%%%%%%%%%%%%%%%%%%%%%%%%%%%%%

We have obtained the one-loop soft-gluon current for two massive emitters,
known previously through $\mathcal{O}(\epsilon)$~\cite{Bierenbaum:2011gg,Czakon:2018iev},
in closed form in $d$ dimensions and at every order in $\epsilon$, in both its
real and its imaginary part. The only master integral not known in closed form
in the time-like region, the box integral $M_3$, was obtained from its
differential equations. In the variables $x$ and $\kappa$, which separate the
relative velocity of the heavy quarks from the emission angle of the gluon, the
equations are integrated from threshold, where the boundary values are known
exactly in $\epsilon$. Solved at fixed $\epsilon$, the equations give $M_3$ in
closed form, eq.~\eqref{eq:M3closed}, in terms of two Appell functions $F_1$ and Gauss
hypergeometric functions ${}_2F_1$. Their arguments lie between $0$ and $1$ in
the entire physical region. Solved order by order, the same equations give an
explicit formula, eq.~\eqref{eq:allorders}, for the coefficient of every order in
$\epsilon$. Each coefficient is a linear combination of Goncharov polylogarithms (GPLs) of the single
argument $x$ with letters from the alphabet $\{0,1,\kappa\}$, without products of GPLs.
Through $\mathcal{O}(\epsilon)$ our results reproduce those
of~\cite{Bierenbaum:2011gg}. The orders $\epsilon^2$, $\epsilon^3$ and
$\epsilon^4$ are new. They are given explicitly or in electronic form, and are
checked against \texttt{AMFlow} and against a second calculation in the
variables $y$ and $r$. The results for pairs
with at least one massless emitter were already known exactly in $d$ dimensions.
With the result for two massive emitters obtained here, the one-loop soft
current is now known in closed form in $d$ dimensions, and
at every order in $\epsilon$, for any pair of emitters.

Our results provide the one-loop single-emission input for N$^3$LO soft
functions in heavy-quark pair production, such as the 0-jettiness soft
function, whose NNLO coefficients were obtained in~\cite{Bell:2026pou} and confirmed in~\cite{Agarwal:2026dnj}. At
N$^3$LO, the square of $J_a^{(1)\mu}$ requires $g^{(1)}_{ij}$
through $\mathcal{O}(\epsilon^3)$ after the sum over the legs. Numerical
approaches, such as that of~\cite{Bell:2026pou}, may evaluate the dipole and
tripole terms of the soft function separately. The finite part of each
individual term in the sum then requires $g^{(1)}_{ij}$ through $\mathcal{O}(\epsilon^2)$
at NNLO and through $\mathcal{O}(\epsilon^4)$ at N$^3$LO
(see tab.~\ref{tab:orders}).

\backmatter

\bmhead{Acknowledgments}
We thank the Erwin-Schr\"odinger International Institute for Mathematics and
Physics at the University of Vienna for partial support during the Programme
`New Paradigms for Harnessing Quantum Field Theory at Colliders',
July 27 -- August 28, 2026.
This research was funded in whole or in part by the Austrian Science Fund
(FWF) [10.55776/PAT4456325]. R.R.~was supported by the EU’s Horizon Europe research programme [101108359, SoftSERVE-NGL]. 
The research of G.B.~and S.E.~was supported by the Deutsche Forschungs\-gemeinschaft (DFG, German Research Foundation) under grant 396021762 - TRR 257, and by Germany’s Excellence Strategy – Cluster of Excellence ``Color meets Flavor'', EXC 3107 – Project-ID 533766364. 
\texttt{Claude} AI agents were used in this work for coding and writing. The authors take full responsibility for the results and the content of this article.

\begin{appendices}
\section{Integrals for the closed form of $\Mc_3$}
\label{app:integrals}
\ifdefined\theHequation\renewcommand{\theHequation}{app\Alph{section}.\arabic{equation}}\fi

We evaluate the integral of eq.~\eqref{eq:desol} for
$\mathrm{Re}\,\epsilon<0$. With eqs.~\eqref{eq:M12b}, \eqref{eq:xkinverse},
\eqref{eq:row5} and~\eqref{eq:Hhom}, its integrand is
\begin{equation}
\begin{split}
\frac{S(t)}{H(t)}&=\underbrace{-\frac{2b_1\kappa^{\epsilon}}{t^{1+2\epsilon}}\,\frac{(1-t)^{\epsilon}}{1-t/\kappa}}_{\text{(a)}}\\
&\quad\underbrace{-\frac{b_2}{4}\,\kappa^{-\epsilon}\,\frac{(\kappa-t)^{2\epsilon}}{(1-t)^{1+\epsilon}}}_{\text{(b)}}\\
&\quad\underbrace{-\frac{b_1\,(\kappa-t)^{2\epsilon}}{\kappa^{\epsilon}\,t^{2\epsilon}}\Bigl[\frac{2}{t}+\frac{1-h(t)}{1-t}\Bigr]}_{\text{(c)}}\,.
\end{split}
\label{eq:integrand}
\end{equation}
Part (a) contains the terms with $\Mch_1$, and part (b) the term of
$\Mch_2'$ proportional to $b_2$. Part (c) contains the terms with $\Mc_1$ and
the term of $\Mch_2'$ with the function $h$. Eq.~\eqref{eq:desol} is
linear in $S$, so that
\begin{equation}
\Mc_3=\Mc_3^{(a)}+\Mc_3^{(b)}+\Mc_3^{(c)}\,,
\end{equation}
where each term is given by eq.~\eqref{eq:desol} with the corresponding part
of the integrand. We write each term with its full prefactor, using
eq.~\eqref{eq:Hhom}.

\paragraph{Part (a)} With $t=xw$, $-2\epsilon\,x^{2\epsilon}$ times the
integral is the Euler integral~\eqref{eq:F1def} with $z=x/\kappa$, so that
\begin{equation}
\begin{split}
\Mc_3^{(a)}&=-2\epsilon\,b_1\,x^{2\epsilon}(1-x)^{-\epsilon/2}\Bigl(1-\frac{x}{\kappa}\Bigr)^{-\epsilon}\\
&\quad\times\int_0^x dt\,\frac{(1-t)^{\epsilon}}{t^{1+2\epsilon}\,(1-t/\kappa)}\\
&=b_1\,(1-x)^{-\epsilon/2}\Bigl(1-\frac{x}{\kappa}\Bigr)^{-\epsilon}\\
&\quad\times F_1\Bigl(-2\epsilon;-\epsilon,1;1-2\epsilon;x,\frac{x}{\kappa}\Bigr)\,.
\end{split}
\label{eq:parta}
\end{equation}
This is the term with $b_1$ and $k=\kappa$ of eq.~\eqref{eq:M3closed}.

\paragraph{Part (b)} The factor $t^{2\epsilon}$ of $\Mch_2'$ cancels
the factor $t^{-2\epsilon}$ of $1/H(t)$. With the substitution $s=(\kappa-1)/(\kappa-t)$,
which maps $t=0$ to $s=1-1/\kappa$ and $t=x$ to $s=1/\hat\kappa$,
\begin{equation}
\begin{split}
\Mc_3^{(b)}&=-\frac{\epsilon\,b_2}{4}\,\frac{x^{2\epsilon}(1-x)^{-\epsilon/2}}{[\kappa(\kappa-x)]^{\epsilon}}\\
&\quad\times\int_0^x dt\,\frac{(\kappa-t)^{2\epsilon}}{(1-t)^{1+\epsilon}}\\
&=-\frac{\epsilon\,b_2}{4}\,\frac{x^{2\epsilon}(1-x)^{-\epsilon/2}(\kappa-1)^{\epsilon}}{[\kappa(\kappa-x)]^{\epsilon}}\\
&\quad\times\int_{1-1/\kappa}^{1/\hat\kappa}\frac{ds}{[s(1-s)]^{1+\epsilon}}\,.
\end{split}
\label{eq:partbint}
\end{equation}
The function $\xi_\epsilon$ of eq.~\eqref{eq:xidef} has the integral
representation
\begin{equation}
\xi_\epsilon(v)=-\epsilon\,\bigl[v(1-v)\bigr]^{\epsilon}\int_{1/2}^{v}\frac{ds}{[s(1-s)]^{1+\epsilon}}\,,
\label{eq:xiint}
\end{equation}
and is odd under $v\to1-v$. We split the integral in
eq.~\eqref{eq:partbint} at $s=1/2$. This gives
\begin{equation}
\begin{split}
\Mc_3^{(b)}={}&\frac{b_2}{4}\,x^{2\epsilon}(1-x)^{-\epsilon/2}\\
&\times\sum_{k\in\{\kappa,\hat\kappa\}}\Bigl(1-\frac{x}{k}\Bigr)^{-\epsilon}\xi_\epsilon\Bigl(\frac{1}{k}\Bigr)\,,
\end{split}
\label{eq:potsingle}
\end{equation}
i.e.~the two terms with $b_2$ of eq.~\eqref{eq:M3closed}.

\paragraph{Part (c)} The integrand of part (c) contains the function $h$,
i.e.\ a hypergeometric function ${}_2F_1$, see eq.~\eqref{eq:connection}, so the
integral is not of the form of eq.~\eqref{eq:F1def}. It nevertheless gives
\begin{equation}
\begin{split}
\Mc_3^{(c)}&=-\epsilon\,b_1\,\frac{x^{2\epsilon}(1-x)^{-\epsilon/2}}{[\kappa(\kappa-x)]^{\epsilon}}\\
&\quad\times\int_0^x dt\,\frac{(\kappa-t)^{2\epsilon}}{t^{2\epsilon}}\Bigl[\frac{2}{t}+\frac{1-h(t)}{1-t}\Bigr]\\
&=b_1\,(1-x)^{-\epsilon/2}\Bigl(1-\frac{x}{\hat\kappa}\Bigr)^{-\epsilon}\\
&\quad\times F_1\Bigl(-2\epsilon;-\epsilon,1;1-2\epsilon;x,\frac{x}{\hat\kappa}\Bigr)\,,
\end{split}
\label{eq:partc}
\end{equation}
i.e.~the term with $b_1$ and $k=\hat\kappa$ of eq.~\eqref{eq:M3closed}.

This term is the image of $\Mc_3^{(a)}$ from eq.~\eqref{eq:parta} under the exchange~\eqref{eq:swapxk}. The symmetry~\eqref{eq:symmetry} of $\Mc_3$ does
not imply this, and we prove eq.~\eqref{eq:partc} directly.

To prove it, we divide both sides of eq.~\eqref{eq:partc} by
$b_1\kappa^{-\epsilon}H(x)$. The left-hand side becomes $-\epsilon$ times the
integral, and the right-hand side becomes
\begin{equation}
\begin{split}
R(x)={}&\frac{(\kappa-x)^{2\epsilon}}{x^{2\epsilon}(1-x)^{\epsilon}}\\
&\times F_1\Bigl(-2\epsilon;-\epsilon,1;1-2\epsilon;x,\frac{x}{\hat\kappa}\Bigr)\,.
\end{split}
\label{eq:Rdef}
\end{equation}
For $\mathrm{Re}\,\epsilon<0$ both vanish at $x=0$. They are therefore equal
if they have the same derivative with respect to $x$ at fixed $\kappa$. The
derivative of the left-hand side is $-\epsilon$ times the integrand of
eq.~\eqref{eq:partc} at $t=x$. For $R(x)$ we write the Appell function as an integral. Let
\begin{equation}
\begin{gathered}
F(x,z)=\int_0^1 dw\,w^{-1-2\epsilon}\,\frac{(1-xw)^{\epsilon}}{1-zw}\,,\\
G(x)=\int_0^1 dw\,w^{-1-2\epsilon}\,(1-xw)^{\epsilon-1}\,.
\end{gathered}
\label{eq:FG}
\end{equation}
By eq.~\eqref{eq:F1def}, the Appell function in eq.~\eqref{eq:partc} is
$-2\epsilon\,F(x,x/\hat\kappa)$, so that
\begin{equation}
R(x)=-2\epsilon\,\frac{(\kappa-x)^{2\epsilon}}{x^{2\epsilon}(1-x)^{\epsilon}}\,
F\Bigl(x,\frac{x}{\hat\kappa}\Bigr)\,.
\label{eq:RF}
\end{equation}
The partial derivatives of $F$ are
\begin{equation}
\begin{gathered}
\frac{\partial F}{\partial x}=-\frac{\epsilon\,(G-F)}{x-z}\,,\\
z\,\frac{\partial F}{\partial z}=\frac{(1-x)^{\epsilon}}{1-z}+2\epsilon\,F+\frac{\epsilon\,x\,(G-F)}{x-z}\,.
\end{gathered}
\label{eq:dF}
\end{equation}
The first follows by differentiating under the integral sign and using
partial fractions in $w$. For the second we write
\begin{equation}
\frac{zw}{(1-zw)^2}=w\,\frac{\partial}{\partial w}\,\frac{1}{1-zw}
\end{equation}
and integrate by parts in $w$. At fixed $\kappa$, the second argument of $F$ in
eq.~\eqref{eq:RF} depends on $x$:
\begin{equation}
z=\frac{x}{\hat\kappa}=\frac{x(\kappa-1)}{\kappa-x}\,.
\label{eq:zray}
\end{equation}
Eqs.~\eqref{eq:dF} then give the total derivative
\begin{equation}
\frac{dF}{dx}=\frac{\epsilon\,(G-F)}{1-x}+\frac{(1-x)^{\epsilon-1}}{x}
+\frac{2\epsilon\,\kappa\,F}{x(\kappa-x)}\,.
\label{eq:dFtot}
\end{equation}
The terms proportional to $F$ cancel the derivative of the prefactor of $F$
in eq.~\eqref{eq:RF}. The Appell function therefore drops out, and
\begin{equation}
\begin{split}
\frac{dR}{dx}={}&-2\epsilon\,\frac{(\kappa-x)^{2\epsilon}}{x^{2\epsilon}}\\
&\times\Bigl[\frac{\epsilon\,G(x)}{(1-x)^{1+\epsilon}}+\frac{1}{x(1-x)}\Bigr]\,.
\end{split}
\label{eq:dR}
\end{equation}
The function $G$ is a hypergeometric function ${}_2F_1$,
\begin{equation}
\begin{split}
G(x)&=-\frac{1}{2\epsilon}\,{}_2F_1(1-\epsilon,-2\epsilon;1-2\epsilon;x)\\
&=-\frac{(1-x)^{\epsilon}}{2\epsilon}\,{}_2F_1(1,-\epsilon;1-2\epsilon;x)\\
&=-\frac{(1-x)^{\epsilon}}{2\epsilon}\,\bigl[1+h(x)\bigr]\,.
\end{split}
\label{eq:Gh}
\end{equation}
The first equality is Euler's integral representation, and the second is
Euler's transformation. The third follows from the relation
\begin{equation}
{}_2F_1(1,b;c;x)=1+\frac{b\,x}{c}\,{}_2F_1(1,b+1;c+1;x)
\label{eq:contig}
\end{equation}
with $b=-\epsilon$ and $c=1-2\epsilon$, and from the definition of $h$ in
eq.~\eqref{eq:connection}. Inserting eq.~\eqref{eq:Gh} into
eq.~\eqref{eq:dR} gives
\begin{equation}
\frac{dR}{dx}=-\epsilon\,\frac{(\kappa-x)^{2\epsilon}}{x^{2\epsilon}}
\Bigl[\frac{2}{x}+\frac{1-h(x)}{1-x}\Bigr]\,,
\end{equation}
which is the derivative of the left-hand side. This completes the proof.
\end{appendices}

\setlength{\bibsep}{1pt plus 0.5pt}
\bibliography{biblio}

\end{document}